\documentclass[%
 reprint,
preprintnumbers,
 amsmath,amssymb,
 aps,
 prd,
]{revtex4-2}

\usepackage{graphicx}
\usepackage{dcolumn}
\usepackage{bm}
\usepackage[hidelinks]{hyperref}
\hypersetup{colorlinks,citecolor=blue,linkcolor=blue,urlcolor=blue}
\usepackage{xcolor}
\usepackage{orcidlink}

\newcommand{\powheg}{\textsc{Powheg}}
\newcommand{\powhegbox}{\textsc{Powheg-Box}}
\newcommand{\powhegres}{\textsc{Powheg-Box-Res}}

\newcommand{\madgraphold}{\textsc{MadGraph 4}}
\newcommand{\lhapdf}{\textsc{Lhapdf}}
\newcommand{\mcfm}{\textsc{Mcfm}}
\newcommand{\recola}{\textsc{Recola}}
\newcommand{\pythia}{\textsc{PYTHIA}}
\newcommand{\rivet}{\textsc{Rivet}}
\newcommand{\nlox}{\textsc{NLOX}}
\newcommand{\fastjet}{\textsc{FastJet}}

\newcommand{\ttA}{t\bar{t}\gamma}
\newcommand{\ttAoffshell}{e^+\nu_e\mu^-\bar{\nu}_\mu b\bar{b}\gamma}
\begin{document}

\preprint{\includegraphics[width=2cm]{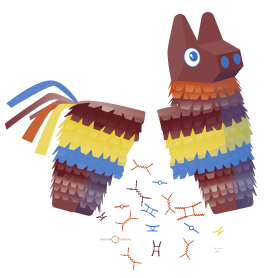}}

\title{Resonance-aware NLO+PS predictions for off-shell $t\bar
  t\gamma$ production \\ at the LHC in the dilepton channel}

\author{F. Febres Cordero\,\orcidlink{0000-0002-1389-4950}}
\email{ffebres@hep.fsu.edu}
\author{A. Haidet\,\orcidlink{0009-0000-5584-5228}}%
\email{ahaidet@hep.fsu.edu}
\author{L. Reina\,\orcidlink{0000-0002-9268-5187}}%
\email{reina@hep.fsu.edu}
\affiliation{
Physics Department, Florida State University, Tallahassee,
Florida 32306-4350, USA
}
\author{M. Kraus\,\orcidlink{0000-0001-6668-6699}}
\email{mkraus@fisica.unam.mx}
\affiliation{
Departamento de Física Teórica, Instituto de Física, Universidad
Nacional Autónoma de México, Cd. de México C.P. 04510, México
}
\date{\today}

\begin{abstract}
We present the calculation of $pp\rightarrow \ell^+\nu_\ell\ell^{\prime
-}\bar{\nu}_{\ell^\prime} b\bar{b}\gamma$ ($\ell,\ell^\prime=e,\mu,\tau$) at
next-to-leading order (NLO) QCD matched to parton shower in the \powhegres{}
framework. We discuss in detail the comparison of our results to those
obtained using the on-shell calculation of $pp\rightarrow
t\bar{t}\gamma$ with approximate top-quark and $W$-boson decays. We
also present a comparison with the corresponding measurements
performed recently by the ATLAS and CMS collaborations at the Large
Hadron Collider (LHC). This is the first time that a fully off-shell NLO QCD calculation for $t\bar{t}\gamma$
production at hadron colliders has been matched to a parton shower. While the
two approaches agree on fiducial cross sections at the level of a few percent,
the off-shell calculation predicts sizably different shapes in regions
sensitive to photon emission from $b$ quarks and to hard QCD radiation, where
it also yields a more consistent description of the data.
\end{abstract}

\maketitle


\section{Introduction}
\label{sec:introduction}
The Large Hadron Collider (LHC) has established a comprehensive precision
physics program that will reach full potential during its upcoming
high-luminosity run (HL-LHC). Based on Run 2 and preliminary Run 3 results, the
projected accuracy in measuring a broad spectrum of physical observables will
largely outperform previous expectations~\cite{ATLAS:2022hsp,ATLAS:2025eii}. In
this context, top-quark ($t$) measurements play a crucial role in providing
precision measurements of Standard Model (SM) fundamental parameters such as
the top-quark mass ($m_t$), and in testing some of its least constrained
sectors such as the couplings of the top quark to the Higgs boson ($H$) and the
electroweak gauge bosons ($W,Z,\gamma$).

Given its extremely short lifetime, the top quark gives unique access to direct
measurements of its properties since it is less affected by long-distance QCD
effects as compared to lighter quarks. In this context, the production of a
top-quark pair with photons ($pp\rightarrow \ttA$) is particularly interesting
because it allows for a direct measurement of the top-quark electric
charge~\footnote{The top-quark electric charge has been so far measured in
$t\bar{t}$ production through its decay products ($W$ and $b$
quark)~\cite{ATLAS:2013mkl,D0:2014oid}.} and of the $\ttA$ coupling structure
through various kinematic distributions~\cite{Baur:2001si, Baur:2004uw,
Schulze:2016qas}. Studies of $\ttA$ production have explored the possibility of
anomalous top-quark electromagnetic couplings both in the context of  specific
new-physics models and in terms of more general effective
interactions~\cite{Bouzas:2012av, BessidskaiaBylund:2016jvp, Durieux:2019rbz,
Bissmann:2019gfc, Miralles:2021dyw}.  Furthermore, the complementarity of
$\ttA$ and $t\bar{t}$ production in providing indirect sensitivity to
new-physics effects through the top-quark charge asymmetry has been explored in
several studies~\cite{Aguilar-Saavedra:2014vta, Aguilar-Saavedra:2018gfv,
Bergner:2018lgm}.

Experimentally, $\ttA$ production is identified through signatures that include
a hard photon and the decay products of the $t\bar{t}$ pair, namely two $b$
jets, and either two opposite-sign leptons and missing transverse energy or
single-lepton plus light jets and missing energy~\cite{CDF:2011ccg,
ATLAS:2015jos, ATLAS:2017yax, ATLAS:2018sos, ATLAS:2020yrp, ATLAS:2024hmk,
CMS:2021klw, CMS:2022lmh, CMS:2025zbe}.  A large fraction of such events
contain photons that can be statistically interpreted as coming from the decay
products of the top quarks, as well as from initial-state quarks. There are
also contributions that are associated with single-resonant (single top) and
non-resonant processes. Although a sample of events enriched with
double-resonant contributions and prompt photon production can be isolated
through tailored selection cuts which essentially define \textit{on-shell}
$\ttA$ production, such an analysis invariably leads to measurement
ambiguities. 
A safer choice would be to extract parameters related to the $\ttA$ process by
comparing theory and experiment not for on-shell $\ttA$ production but for the
corresponding \textit{off-shell} signature of choice (e.g.
$ \ell^+\nu_\ell\ell^{\prime-}\bar{\nu}_{\ell^\prime} b\bar{b}\gamma$ where $\ell,\ell^\prime=e,\mu,\tau$),
provided theoretical predictions of sufficient accuracy were available for
such a high-multiplicity process.

Indeed, substantial theoretical progress has been made over the years in
sharpening the predictions needed for the phenomenological analysis of
$pp\rightarrow \ttA$ production.  Theoretical predictions for hadronic $\ttA$
on-shell production, with stable top quarks, have been obtained including the
next-to-leading-order (NLO) of QCD~\cite{Duan:2009kcr, Duan:2011zxb,
Campbell:2012uf, Maltoni:2015ena} and QCD plus electroweak
(EW)~\cite{Duan:2016qlc, Pagani:2021iwa} corrections. Recently, approximate
next-to-next-to-leading-order (NNLO) QCD results have
appeared~\cite{Kidonakis:2022qvz} and important steps towards a complete NNLO
QCD calculation have also been taken~\cite{Bera:2025upg, Wang:2025kpk,
Bera:2026qxx}. Beyond on-shell production, $pp\rightarrow \ttA$ production
including top-quark decays in the narrow-width approximation (NWA) and
accounting for photon emission from both production and decay was first
computed at NLO QCD in Ref.~\cite{Melnikov:2011ta}.  Complete NLO QCD and EW
corrections in the NWA have been presented in Ref.~\cite{Stremmer:2024ecl}.
The fixed-order NLO QCD calculation of $pp\rightarrow \ttA$ on-shell production
has been interfaced with parton shower event generators, implementing top
decays either through the parton shower event generator of
choice~\cite{Kardos:2014zba} or through approximate leading-order (LO)
spin-correlated matrix elements~\cite{Pagani:2021iwa} interfaced to the
fixed-order calculation in the NWA. The fully decayed off-shell $pp\rightarrow
\ttAoffshell$ signature has been first calculated at fixed-order NLO QCD in
Refs.~\cite{Bevilacqua:2018woc, Bevilacqua:2018dny, Bevilacqua:2019quz}.
Finally, the effect of different photon-isolation prescriptions on the fully
off-shell calculation has been studied at NLO QCD in
Ref.~\cite{Stremmer:2024zhd}.

The phenomenological study of experimental signatures such as $pp\rightarrow
\ttAoffshell$ can be further improved by matching the NLO QCD off-shell
calculation with parton-shower event generators.  This removes ambiguities in
the comparison of theoretical predictions to experimental measurements which
apply specific fiducial selection cuts on final-state leptons and jets. This
more accurate comparison at the signature level will remove the need for
\textit{unfolding} (intrinsically off-shell) experimental data to match
on-shell $pp\rightarrow \ttA$ theory predictions, therefore avoiding the model
dependence that unfolding introduces into the resulting data sets.
Resonance-aware NLO+PS generators that include off-shell and non-resonant
effects are by now available for $t\bar t$ and $tW$
production~\cite{Jezo:2016ujg,Jezo:2023rht}, for $t\bar t+tW$ production in
association with a Higgs boson~\cite{Hurley:2026aby}, and for $t$- and
$s$-channel single-top production~\cite{vanBeekveld:2026mjv}, but not yet for
$\ttA$ production.

In this article we present for the first time the calculation of $pp\rightarrow \ell^+\nu_\ell\ell^{\prime
-}\bar{\nu}_{\ell^\prime} b\bar{b}\gamma$ ($\ell,\ell^\prime=e,\mu,\tau$)) at NLO
QCD matched to parton shower in the \powhegres{}~\cite{Jezo:2015aia} framework
and discuss in detail both the comparison with the corresponding results based
on the on-shell calculation combined with approximate top-quark and $W$-boson
decays in the NWA, and the comparison with recent ATLAS and CMS results for
$\ttA$ production at the LHC~\cite{ATLAS:2024hmk, CMS:2025zbe}.

The paper is organized as follows. In Sec.~\ref{sec:setup} we describe the
implementation of both off-shell and on-shell calculations, and discuss several
aspects of the modeling of events to be compared with both ATLAS and CMS data.
In Sec.~\ref{sec:theory-comp} we compare off-shell and on-shell predictions at
the differential level, while in Sec.~\ref{sec:data} we compare off-shell and
on-shell results to both ATLAS and CMS measurements.  Concluding remarks are
presented in Sec.~\ref{sec:conclusions}.

\section{Computational framework}
\label{sec:setup}
In this section, we discuss the main technical aspects of our calculations.
First, we present the new event generator for the full off-shell $pp\to
\ell^+\nu_\ell\ell^{\prime -}\bar{\nu}_{\ell^\prime}b\bar{b}\gamma$ process.
Afterwards, we illustrate how we construct an approximation of the same final
state by employing event generators for $pp\to t\bar{t}$ and $pp\to
t\bar{t}\gamma$.  Finally, after having summarized the employed input
parameters and generation cuts, we define the fiducial phase space volumes used
to obtain the results of our study and compare with ATLAS and CMS measurements.
\subsection{Off-shell calculation}
\label{sec:offshell-calc}
For the calculation of the full off-shell process
$pp\to\ell^+\nu_\ell\ell^{\prime -}\bar{\nu}_{\ell^\prime}b\bar{b}\gamma$ at
NLO QCD accuracy matched to parton showers we use the resonance-aware \powheg{}
method~\cite{Jezo:2015aia} as implemented in the \powhegres{} framework. The
corresponding generator (\texttt{bb4lgamma}) will be available through the
\powhegres{} repository. 

\begin{figure*}[ht!]
 \includegraphics[width=0.9\textwidth]{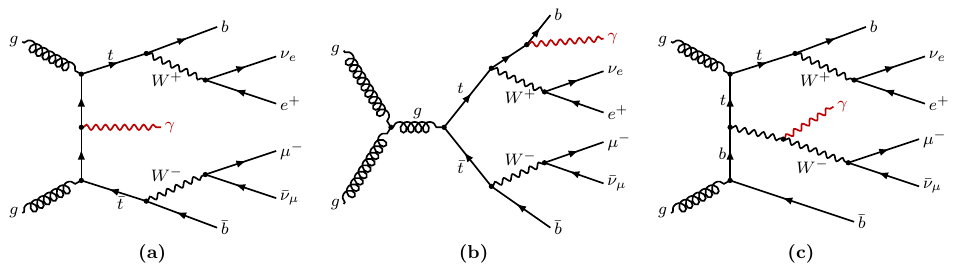}
 \caption{Example tree-level Feynman diagrams: a) photon emission in the
production, b) photon emission in the top-quark decay, c) associated
single-resonant production with photon radiated from a $W$ boson.}
  \label{fig:fd}
\end{figure*}

For illustration purposes, in the following we specialize our discussion to the
case of $\ell=e$ and $\ell^\prime=\mu$, while we will explain later how results
for the full signature have been obtained.  At leading order (LO) the
parton-level scattering amplitudes for $pp\to e^+\nu_e\mu^-
\bar{\nu}_{\mu}b\bar{b}\gamma$ include all diagrams contributing at the
perturbative order $\mathcal{O}(\alpha_s^2\alpha^5)$. Working at the level of
the fully decayed signature not only includes the double-resonant top-quark
processes but also single-resonant and non-resonant contributions. Furthermore,
this approach automatically includes all interference and spin-correlation
effects for the decays of unstable particles. Some representative Feynman
diagrams are shown in Fig.~\ref{fig:fd}.
Hence, at LO our calculation is based on matrix elements for 
\begin{equation}
\begin{split}
 gg &\to e^+\nu_e\mu^-\bar\nu_\mu b\bar b\gamma\;, \\
 q\bar{q} &\to e^+\nu_e\mu^-\bar\nu_\mu b\bar b\gamma\;, 
\end{split}
\end{equation}
 where $q = u, d, c, s$. At next-to-leading order (NLO), i.e. at
$\mathcal{O}(\alpha_s^3\alpha^5)$, virtual corrections to the
aforementioned processes need to be taken into account, as well as the
following real radiation processes
\begin{equation}
\begin{split}
 gg &\to e^+\nu_e\mu^-\bar\nu_\mu b\bar b\gamma g\;, \\
 q\bar{q} &\to e^+\nu_e\mu^-\bar\nu_\mu b\bar b\gamma g\;, \\
 qg &\to e^+\nu_e\mu^-\bar\nu_\mu b\bar b\gamma q\;,  \\
 \bar{q}g &\to e^+\nu_e\mu^-\bar\nu_\mu b\bar b\gamma \bar{q}\;. 
\end{split}
\end{equation}
All scattering amplitudes for both tree-level and virtual processes are
computed with \recola{}~\cite{Actis:2016mpe, Denner:2017wsf}, using the
\textsc{Collier} library~\cite{Denner:2016kdg} for one-loop integrals.  The
calculation is performed in the complex-mass scheme~\cite{Denner:1999gp,
Denner:2005fg, Denner:2019vbn} and employs the four-flavor scheme.
Using massive $b$-quarks is only motivated by the fact that the leading-order
cross section is finite, once generation cuts on the photon are imposed, as we
will discuss later.  Nonetheless, we will use five-flavor PDF sets and the
corresponding five-flavor running of $\alpha_s$.  The two schemes are matched
consistently following Ref.~\cite{Cacciari:1998it} by supplementing the virtual
corrections with finite terms, proportional to the Born cross section and to
$\ln(\mu_{R}^2/m_b^2)$ and $\ln(\mu_{F}^2/m_b^2)$, which convert $\alpha_s$ and
the gluon PDF from the four- to the five-flavor scheme. The
same approach has been used for off-shell $t\bar t+tW$ production in
Ref.~\cite{Jezo:2023rht}.

Finally, we briefly discuss how the $e^+\mu^-$-channel is extrapolated to the
generic $\ell^+\ell^{\prime -}$ final state with $\ell,\ell^\prime =
e,\mu,\tau$. First, we assume that lepton mass effects are negligible, then we
rescale the cross section and all event weights by a multiplicity factor of
$9$, which accounts for the $9$ different final states. Afterwards, we choose
at random a new lepton flavor with probability $p =
\mathrm{BR}(W\to\ell\nu_\ell)/\sum_{\ell}\mathrm{BR}(W\to\ell\nu_\ell) = 1/3$
for each $W$ boson, and relabel the charged lepton and the corresponding
neutrino to the new flavor.  The correct Monte Carlo masses of the leptons are
restored using POWHEG's internal routines that reshuffle the momenta, while
keeping the virtualities of the resonances fixed. The limitations of this
approach are that it neglects diagram contributions of $Z/\gamma^* \to
\ell^+\ell^-$ and $Z\to \nu_\ell \bar{\nu}_\ell$ and their interferences with
the $W$-boson diagrams.  However, previous studies~\cite{Bevilacqua:2018woc}
have shown that those contributions affect the cross section only at the
per-mille level and can therefore be neglected. Furthermore, the decays of
$\tau$-leptons are handled by the parton shower itself. The reshuffling of the
decays is performed by post-processing the Les Houches event
files~\cite{Boos:2001cv, Alwall:2006yp} before the parton shower evolution is
applied.
 
\subsection{On-shell calculations}
\label{sec:onshell-calc}
To assess the differences between the matched calculation of the full off-shell
process and the conventionally employed event generators for on-shell
$t\bar{t}\gamma$, we will construct a double-resonant approximation. In the
systematic NWA, the considered dilepton signature receives contributions from
$t\bar{t}\gamma$ as well as $t\bar{t}$ production followed by radiative
top-quark decays. Schematically the NWA has the following contributions
\begin{equation}
\begin{split}
  d\sigma^{\mathrm{NWA}}&=d\sigma_{pp\to\ttA}\,
  \frac{d\Gamma_{t\to b\ell^+\nu}\,d\Gamma_{\bar t\to\bar b\ell^{\prime -}\bar{\nu}^\prime}}{\Gamma_t^2}\\
  &+d\sigma_{pp\to t\bar t}\,
  \frac{d\Gamma_{t\to b\ell^+\nu\gamma}\,d\Gamma_{\bar t\to\bar b\ell^{\prime -}\bar{\nu}^\prime}
       }{\Gamma_t^2}\\
  &+d\sigma_{pp\to t\bar t}\,
  \frac{d\Gamma_{t\to b\ell^+\nu}\,d\Gamma_{\bar t\to\bar b\ell^{\prime -}\bar{\nu}^\prime\gamma}}{\Gamma_t^2}\,,
\label{eq:nwa}
\end{split}
\end{equation}
where production and decay processes are consistently computed at fixed-order
NLO QCD~\cite{Melnikov:2011ta, Bevilacqua:2019quz, Stremmer:2024ecl}. The full
NWA of Eq.~\eqref{eq:nwa} matched to parton showers at NLO QCD accuracy is unavailable. Therefore, we compute further simplified
approximations of the two distinct double-resonant processes. 

The first row of Eq.~\eqref{eq:nwa} is approximated by a conventional NLO+PS
event generator for the on-shell $pp\to t\bar{t}\gamma$ process, which we
implemented in the \textsc{Powheg-Box-V2} framework~\cite{Alioli:2010xd}.
Here, all tree-level matrix elements are taken from
\madgraphold{}~\cite{Alwall_2007}, while the virtual corrections are provided
by the \nlox{} library~\cite{Honeywell:2018fcl, Figueroa:2021txg}. The
top-quark and $W$-boson decays are included following the method of
Ref.~\cite{Frixione_2007}, which has been frequently employed in the
\textsc{Powheg-Box-V2}~\cite{Frixione:2007nw, Alioli:2009je, Re:2010bp,
Alioli:2011as, Hartanto:2015uka, FebresCordero:2021kcc, Ghezzi:2021rpc,
Jezo:2021smh}, and guarantees spin-correlated decays with leading-order
accuracy. While NLO QCD corrections to the decay are missing, it has been shown
in Ref.~\cite{Alsairafi:2025rjd} that the parton shower can account for the
bulk of the radiative corrections most of the time.

The second and third rows of Eq.~\eqref{eq:nwa} involve radiative top-quark
decays, which cannot be recovered using the same method as before. To account
for these contributions we employ the \texttt{hvq}
generator~\cite{Frixione:2007nw} that also includes leading-order top-quark
decays. Thus, we obtain events for the following process
\begin{equation}
pp \to t\bar{t} \to \ell^+\nu_\ell\ell^{\prime -}\bar\nu_{\ell^\prime}b\bar{b}\;,
\end{equation}
and generate photon emission from the decay through the QED shower. In
general, this procedure would introduce a double counting of photon emissions
originating from the production process. Therefore, we allow QED emissions only
from leptons for the $pp \to t\bar{t}$ calculation, and no QED shower evolution is employed in the case of the $pp\to
t\bar{t}\gamma$ process. We want to stress that this constitutes only a crude
approximation of the $t\bar{t}$ contribution, as photon emissions inside the
top-quark decays are only described by the soft and collinear shower
approximation.

\subsection{Generation cuts and real-emission contributions}
\label{sec:gencuts_damping}
In both the full off-shell and the on-shell $t\bar{t}\gamma$ computations we
will need to impose further phase space restrictions to make the calculation
infrared finite. We impose the following generation cuts
\begin{equation}
 p_T^{\textrm{gen}}(\gamma) > 10~\text{GeV}\;, \qquad \Delta R^{\textrm{gen}}(\gamma, \ell) > 0.1\;,
\end{equation}
where the latter is only used in the full off-shell calculation. In the
presence of additional QCD radiation at NLO  we are forced to either isolate
the photon or employ fragmentation functions to remove collinear singularities.
We choose to employ the smooth-cone isolation procedure of
Ref.~\cite{Frixione:1998jh}, which rejects events if they violate the following
condition
\begin{equation}
 \sum_i E_T(i)\Theta(R-\Delta R(\gamma, i)) \leq E_T(\gamma)\left(\frac{1-\cos(R)}{1-\cos(\delta_0)}\right)\;,
\end{equation}
for all $R\leq \delta_0$ where $E_T(i)$ is the transverse energy of the
$i^\textrm{th}$ parton and $\Delta R(\gamma, i)=\sqrt{\Delta \Phi(\gamma,
i)^2+\Delta \eta(\gamma, i)^2}$ is the \textit{angular} separation (in
pseudorapidity and azimuthal angle) between the photon and $i^\textrm{th}$
parton. Note that the sum includes the massive $b$-quark, which does not
generate a collinear divergence. $\delta_0$ defines the size of the isolation
cone, which we take to be $\delta_0=0.1$. We explicitly verified that the
chosen generation cuts do not have a significant impact on the phenomenological
results presented later on.

Furthermore, the presence of the generation cuts has important consequences for
the \powheg{} method, as the Sudakov form factor has the ratio $R/B$ of real
$(R)$ and Born $(B)$ matrix elements in the argument. Due to the generation
cuts, we will have contributions that fulfill $B=0$, i.e. real radiation
contributions that cannot be reached by an emission from a Born event.
Therefore, the so-called \textit{Born-zero damping
function}~\cite{Alioli:2008gx} is mandatory for our calculations. In all
generality, the \powhegbox{} splits the real-emission matrix elements for each
singular region $\alpha$ into a singular $R^s_\alpha$ and a hard part
$R^h_\alpha$, according to 
\begin{equation}
\begin{split}
 R_\alpha &= R^s_\alpha + R^h_\alpha\;, \\
 R^s_\alpha &= F_{\mathrm{damp}}(k_T^2)\, F_{\mathrm{bz}}(\Phi_{n+1})R_\alpha\;,\\
 R^h_\alpha &= \left[1-F_{\mathrm{damp}}(k_T^2)\, F_{\mathrm{bz}}(\Phi_{n+1})\right]R_\alpha\;.
\end{split}
\end{equation}
Here $F_{\mathrm{bz}}(\Phi_{n+1})$ is the Born-zero damping function that acts
on the real-emission phase space point $\Phi_{n+1}$, and is defined by
\begin{equation}
F_{\mathrm{bz}}(\Phi_{n+1}) = \Theta(h_{\mathrm{bz}}B\otimes P_\alpha - R_\alpha)\;,
\end{equation}
where $h_{\mathrm{bz}} = 5$ is a constant and $B\otimes P_\alpha$ is the soft
and collinear approximation of $R_\alpha$, which is proportional to the
underlying Born matrix element $B$. In contrast, the function
$F_{\mathrm{damp}}(k_T^2)$ is defined by
\begin{equation}
 F_{\mathrm{damp}}(k_T^2) = \frac{h^2_{\mathrm{damp}}}{h^2_{\mathrm{damp}} + k_T^2}\;,
\end{equation}
where $k_T$ is the transverse momentum of the emission, and the function damps
hard radiation. We choose $h_{\mathrm{damp}} = m_t$. Ultimately, only the soft
part $R^s_\alpha$ is exponentiated in the \powheg{} Sudakov form factor and the
hard contribution $R^h_\alpha$ is infrared finite and is treated as an
additional fixed-order contribution.

\subsection{Input parameters}
\label{sec:inputs}
We consider the LHC at a center-of-mass energy of $\sqrt{s}=13$ TeV and use the
following input parameters as taken from the 2026
PDG~\cite{ParticleDataGroup:2026aaa}
\begin{equation}
\begin{aligned}
& G_\mu = 1.1663785\cdot 10^{-5}~\text{GeV}^{-2}\qquad & m_t = 172.6~\text{GeV}\;, \\
&M^{\mathrm{OS}}_W = 80.3625~\text{GeV}\;, \qquad &\Gamma^{\mathrm{OS}}_W = 2.14~\text{GeV}\;, \\
&M^{\mathrm{OS}}_Z = 91.1879~\text{GeV}\;, \qquad &\Gamma^{\mathrm{OS}}_Z = 2.4955~\text{GeV}\;, \\
&M_H = 125.13~\text{GeV}\;, \qquad &m_b = 4.788~\text{GeV}\;.
\end{aligned}    
\end{equation}
In the calculation of all off-shell matrix elements, unstable particles are
internally treated by \recola{} in the complex-mass scheme by replacing their
mass with a complex-valued parameter~\cite{Denner:1999gp, Denner:2005fg,
Denner:2019vbn},
\begin{equation}
  \mu_i^2=M_i^2-i\Gamma_i M_i\,,
\end{equation}
where $M_i$ and $\Gamma_i$ represent the corresponding pole masses and widths,
which can be derived from the on-shell input parameters using
\begin{equation}
M_i \equiv \frac{M^{\mathrm{OS}}_i}{\sqrt{1+\left(\Gamma^{\mathrm{OS}}_i/M^{\mathrm{OS}}_i\right)^2}}\;,
\Gamma_i \equiv \frac{\Gamma^{\mathrm{OS}}_i}{\sqrt{1+\left(\Gamma^{\mathrm{OS}}_i/M^{\mathrm{OS}}_i\right)^2}}\;.
\end{equation}
The electromagnetic coupling $\alpha$ is defined~\cite{Denner:2019vbn,
Pagani:2021iwa} in the $\alpha(0)$-scheme for the emission of the final-state
isolated photon and in the $G_\mu$ scheme everywhere else, where
\begin{equation}
 \alpha_{G_\mu} = \frac{\sqrt{2}}{\pi}G_\mu M_W^2\left(1 -
   \frac{M_W^2}{M_Z^2}\right)\,.
\end{equation}
In practice, all cross sections are calculated  using $\alpha_{G_\mu}$ and
eventually rescaled by a factor $\alpha(0)/\alpha_{G_\mu}$ with $\alpha(0) =
1/137.035999177$. Finally, we use routines in \mcfm{}~\cite{Campbell:2012uf} to
consistently calculate the top-quark width at NLO~\cite{Jezabek:1988iv}
accuracy, giving
\begin{equation}
 \Gamma_t^{\mathrm{NLO}} \approx 1.33302~\text{GeV}\,.
\end{equation}

We employ the CT18NLO parton distribution functions (PDFs)~\cite{Hou:2019efy}
via the \lhapdf~\cite{Buckley:2014ana} interface, and use the value of
$\alpha_s$ from the PDF set. We do not specifically study the uncertainty from
PDF fits since it has been shown to be negligible~\cite{Bevilacqua:2018woc}
compared to the renormalization ($\mu_R$) and factorization ($\mu_F$) scale
uncertainties. We estimate $\mu_R$ and $\mu_F$ unphysical scale uncertainty
following a conventional seven-point variation
($\mu_0/2\le\mu_R,\mu_F\le2\mu_0$, with $1/2\le\mu_R/\mu_F\le2$) with central
value $\mu_0$ given in terms of the transverse energy $E_T=\sqrt{m^2+p_T^2}$ of
all final-state particles, i.e.
\begin{equation}
\mu_R=\mu_F=\mu_0=\frac{H_T}{2}=\frac{1}{2}\sum_{i\in \mathrm{final\, state}}E_T(i)\,,
\end{equation}
where the sum over transverse energies includes all final-state particles, and
is therefore different in the off-shell and on-shell cases. In the off-shell
case it includes all the particles of the fully decayed signature
($\ell^+\nu_\ell\ell^{\prime-}\bar\nu_{\ell^\prime}b\bar{b}\gamma$), while in
the on-shell case the sum consists of the transverse energies of the $t\bar{t}$
pair and the photon for the $\ttA$ component or of the $t\bar{t}$ pair alone
for the $t\bar{t}$ component. In the case of real radiation events the
additional parton is considered in the sum over transverse energies.

Finally, let us discuss the parton shower configuration. All generated Les
Houches event files are showered with \pythia{} v8.3~\cite{Bierlich:2022pfr},
using the CT18NLO PDF set for consistency. Most importantly, we do not include
hadronization effects and multiple parton interactions, such that our final
state after parton shower evolution consists of partons, leptons and photons.
$\tau$ leptons are decayed by \pythia{}, while muons are considered stable. For
the full off-shell process as well as for the $t\bar{t}\gamma$ contribution the
QED shower is switched off.  Only for the $t\bar{t}$ process QED emissions are
taken into account but restricted to emissions from the leptons in the
top-quark decay. The showered events are analyzed at the particle level using
\rivet{}~\cite{Buckley:2010ar, Bierlich:2019rhm}.

\subsection{Fiducial signatures}
\label{sec:fiducial}
Within the computational framework described in this section, we have
obtained total and differential rates for the
$pp\rightarrow\ell^+\nu_\ell\ell^{\prime-}\bar\nu_{\ell^\prime}b\bar{b}\gamma$
($\ell,\ell^\prime=e,\mu,\tau$) process at NLO QCD accuracy.  In
Sec.~\ref{sec:data} we will compare our results to the most recent measurements
from ATLAS~\cite{ATLAS:2024hmk} and CMS~\cite{CMS:2025zbe}, specializing our
calculation to fiducial volumes that retain the most relevant characteristics
of the corresponding experimental measurements~\cite{ATLAS:2024hmk,
CMS:2025zbe}. 

The comparison with ATLAS is based on the official \rivet{} analysis
corresponding to Ref.~\cite{ATLAS:2024hmk}. Here, the dilepton signature
consists of electrons and muons, including those originating from $\tau$
decays, whose transverse momentum and pseudorapidity satisfy the following
conditions: $p_T(\ell)>25$ GeV and $|\eta(\ell)| < 2.5$. 
Exactly one isolated photon with $p_T(\gamma) > 20 $ GeV and $|\eta(\gamma)| <
2.37$ is required.  The isolation of the photon is achieved through the
condition
\begin{equation}
 \sum_i p_T(i)\Theta(0.2-\Delta R(\gamma, i))  < 0.05~p_T(\gamma)\;,
\end{equation}
where the sum runs over all partons in the events. Photons must be well
separated from leptons via $\Delta R(\gamma,\ell) > 0.4$.
Finally, jets are formed using the anti-$k_T$ jet
algorithm~\cite{Cacciari:2008gp} with a separation parameter $R=0.4$, as
implemented in \fastjet{}~\cite{Cacciari:2005hq,Cacciari:2011ma}. At least two
jets are required to have $p_T(j) > 25$ GeV and $|\eta(j)| < 2.5$ and at least
one jet has to be identified as a $b$ jet.  $b$ jets are defined as jets
containing at least one massive $b$ quark.  Finally, jets have to be separated
from leptons by $\Delta R(j, \ell) > 0.4$.

The CMS analysis of Ref.~\cite{CMS:2025zbe} employs a slightly different
fiducial volume definition. Exactly two opposite-sign leptons (electrons or
muons) are required, including, as in the ATLAS case, those that can originate
from $\tau$ decays. Furthermore, selected leptons have to fulfill the following
conditions: $p_T(\ell) >15$ GeV, $|\eta(\ell)| < 2.5$, and $M_{\ell\ell} > 30$
GeV.
As before a single isolated photon with $p_T(\gamma) > 20$ GeV and
$|\eta(\gamma)| < 2.5$ is required. Photon isolation from all partons is
achieved by the following condition,
\begin{equation}
 \sum_i p_T(i) \Theta(0.4 - \Delta R(\gamma, i)) < 0.5~p_T(\gamma)\;,
\end{equation}
and from leptons by requiring $\Delta R(\gamma, \ell) > 0.4$. 
In the CMS case, jets are also defined using the anti-$k_T$ jet algorithm with
$R=0.4$, and at least two jets with $p_T(j) > 30$ GeV and $|\eta(j)| < 2.4$,
one of which is identified as a $b$ jet, are required.  Jets are separated from
leptons by $\Delta R(j, \ell) > 0.4$.

For both analyses, unless stated explicitly, a jet can be either a light or
heavy-flavor jet.

\section{Off-shell versus on-shell predictions}
\label{sec:theory-comp}
In this section we compare theoretical predictions for various differential
cross section distributions between the full off-shell calculation and the
double-resonant approximation. For brevity of the following discussion of the
comparison we have chosen to present the CMS fiducial volume of
Ref.~\cite{CMS:2025zbe}.  Without loss of generality, the drawn conclusions
also apply to the recent ATLAS analysis of Ref.~\cite{ATLAS:2024hmk}, as the
fiducial volumes do not differ significantly.

\begin{figure*}[htbp]
\includegraphics[width=0.48\textwidth]{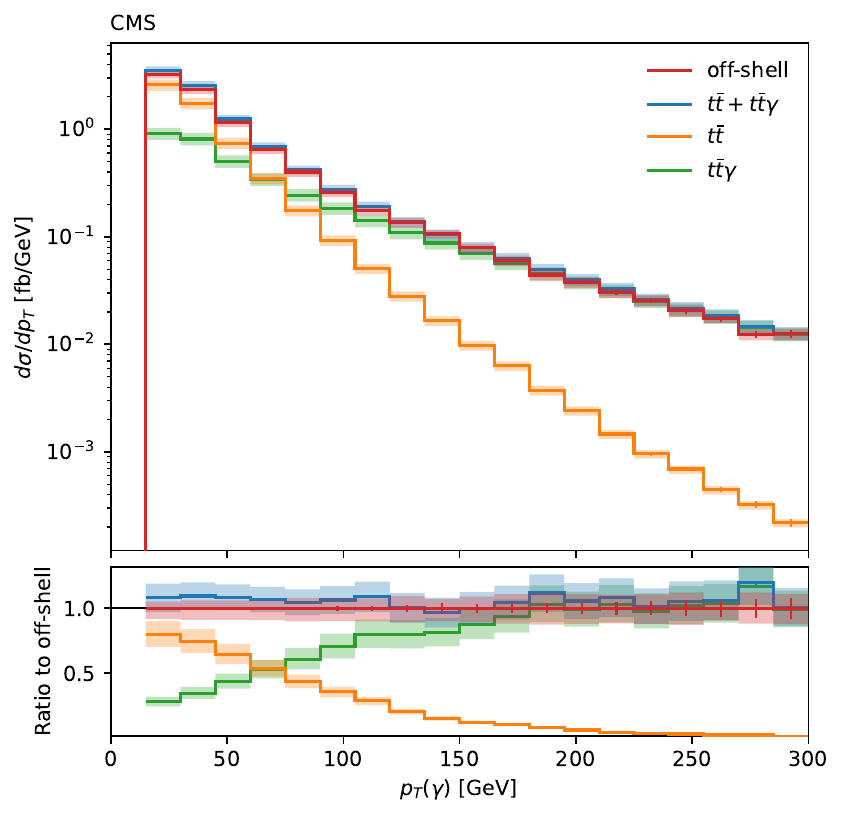}
\includegraphics[width=0.48\textwidth]{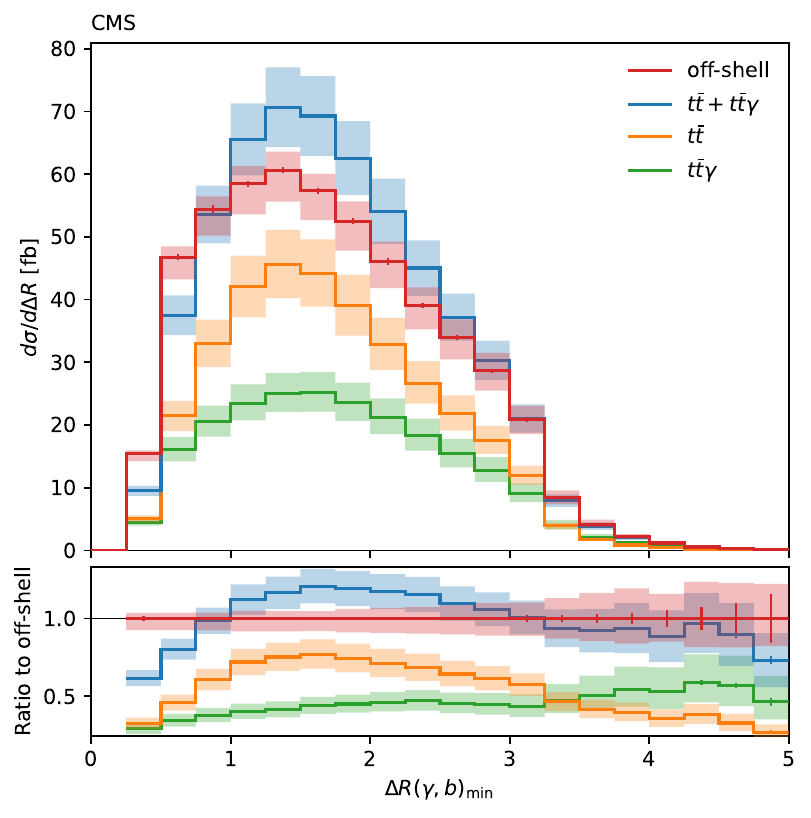}
\caption{Differential cross section distributions as a function of the
transverse momentum of the hard photon (left) and the minimal $\Delta R$
separation between the photon and $b$-jets (right). The uncertainty bands
represent renormalization and factorization scale sensitivity as
explained in the text.}
\label{fig:th_photon_1}
\end{figure*}

\begin{figure*}[htbp]
\includegraphics[width=0.48\textwidth]{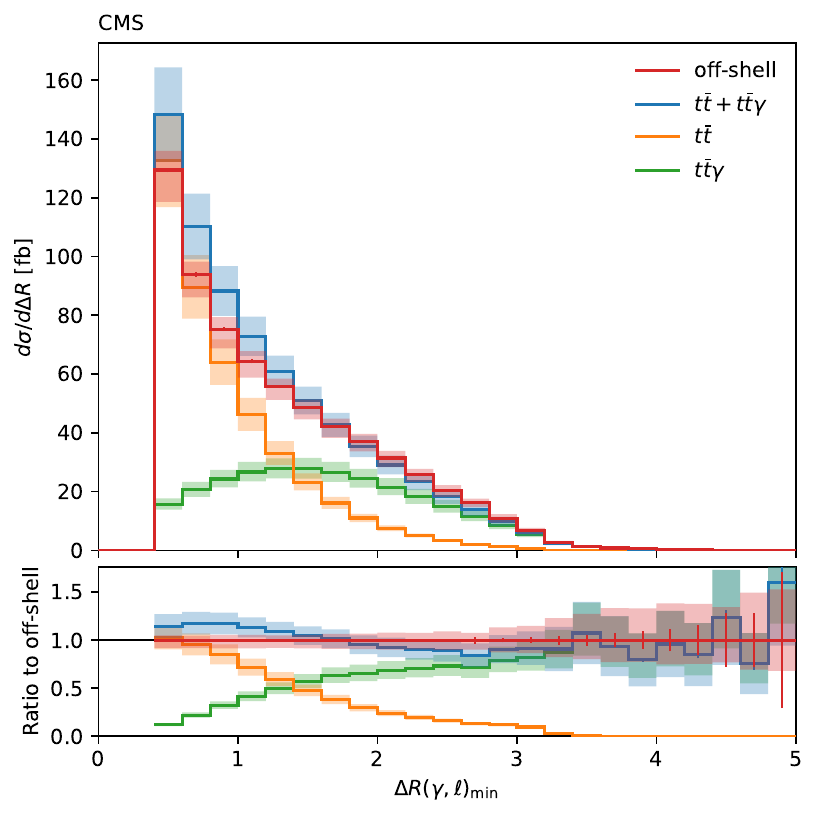}
\includegraphics[width=0.48\textwidth]{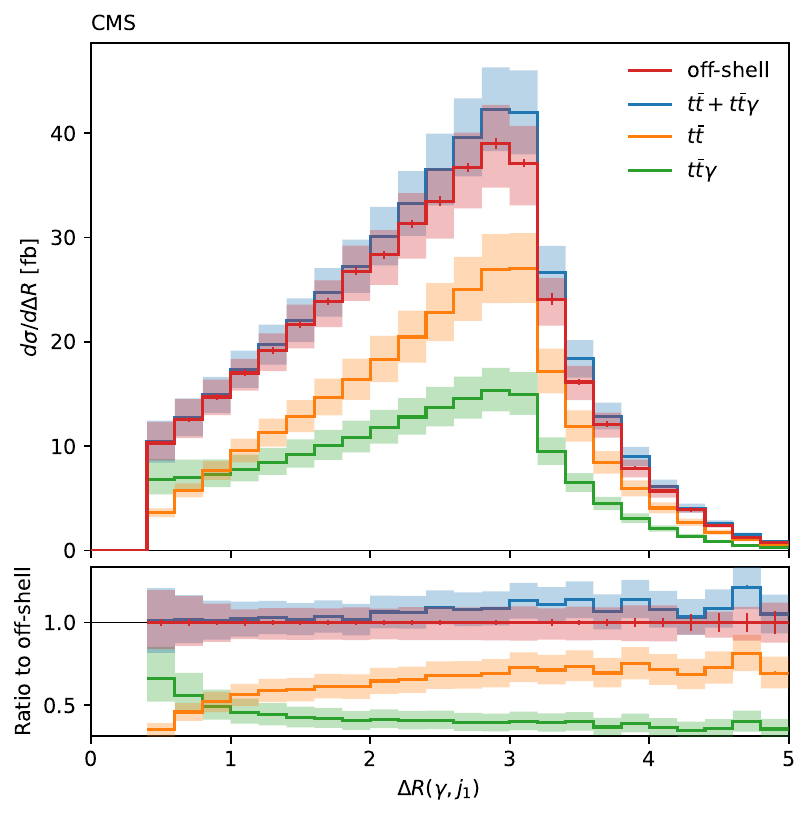}
\caption{Differential cross section distributions as a function of the minimal
$\Delta R$ separation between the photon and leptons (left) and the $\Delta R$
separation between the photon and the hardest light jet (right). The uncertainty bands represent renormalization and factorization scale sensitivity as
explained in the text.}
\label{fig:th_photon_2}
\end{figure*}

\begin{figure*}[htbp]
\includegraphics[width=0.48\textwidth]{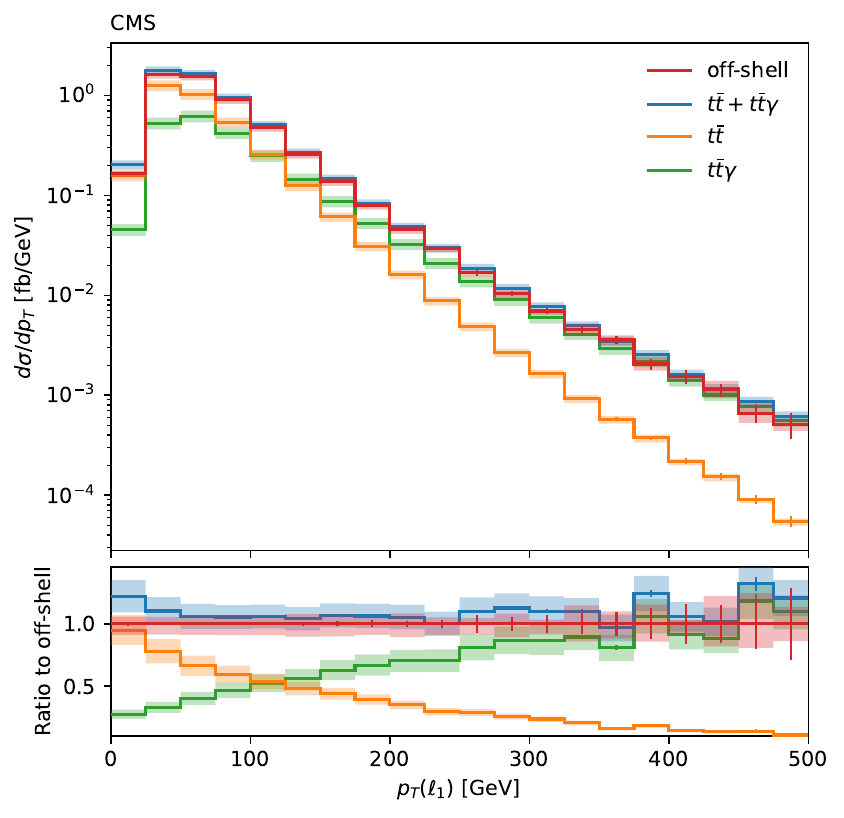}
\includegraphics[width=0.48\textwidth]{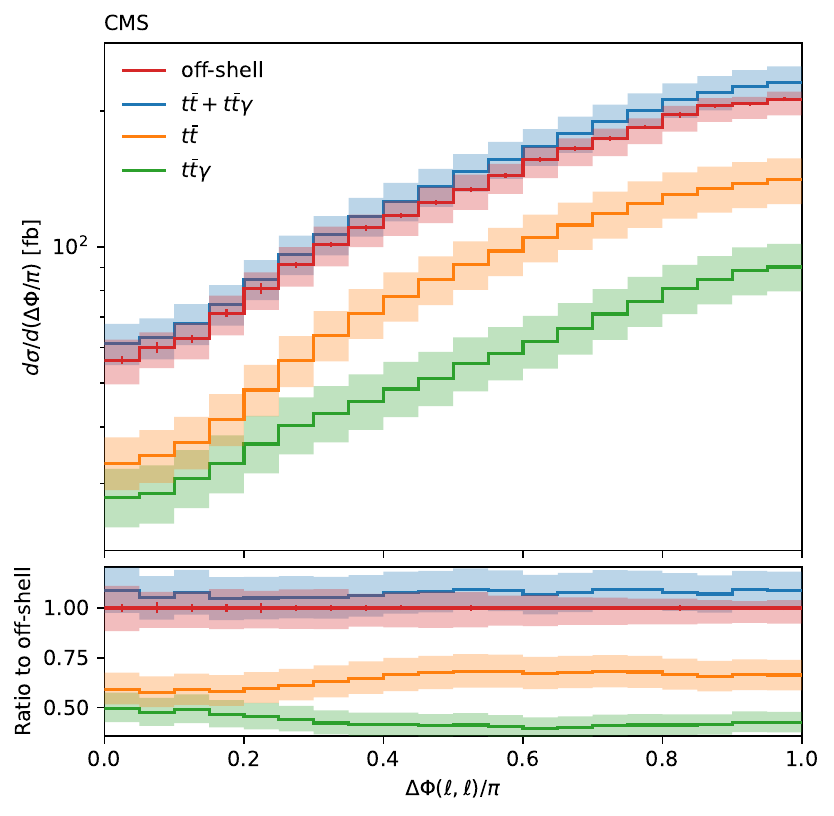}
\caption{Differential cross section distributions as a function of the
transverse momentum of hardest charged lepton (left) and the azimuthal angle
separation $\Delta \Phi$ between the two hardest charged leptons (right). The uncertainty bands represent renormalization and factorization scale sensitivity as
explained in the text.}
\label{fig:th_lepton_1}
\end{figure*}

\begin{figure*}[htbp]
\includegraphics[width=0.48\textwidth]{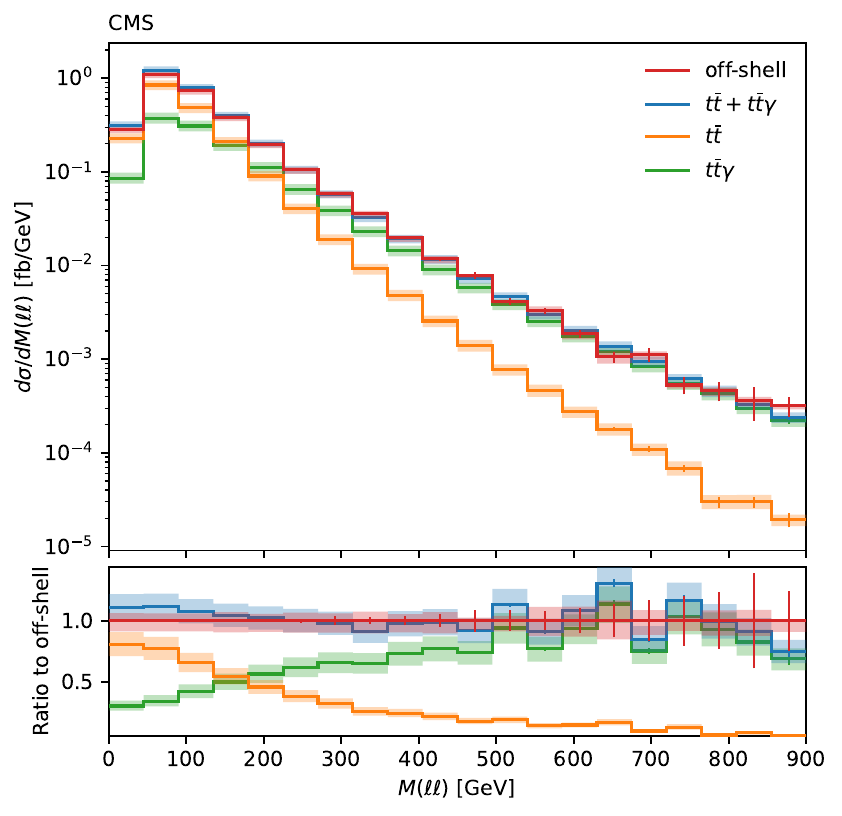}
\includegraphics[width=0.48\textwidth]{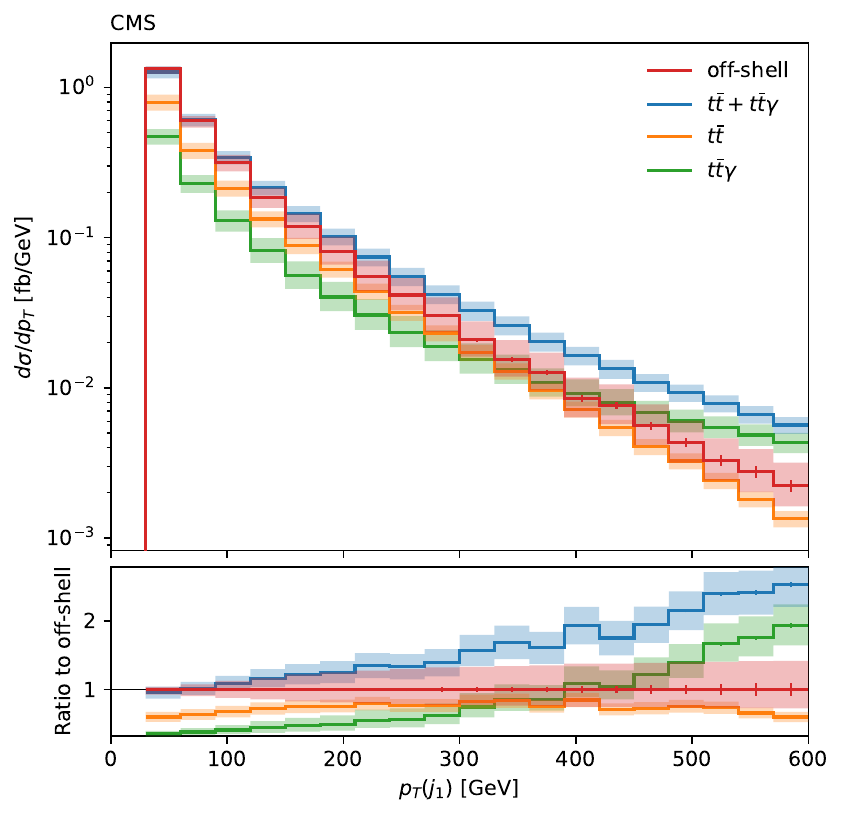}
\caption{Differential cross section distributions as a function of the
invariant mass of the two hardest leptons (left) and the transverse momentum
of the hardest light jet (right). The uncertainty bands represent renormalization and factorization scale sensitivity as explained in the text.}
\label{fig:th_lepton_2}
\end{figure*}

\begin{figure*}[htbp]
\includegraphics[width=0.48\textwidth]{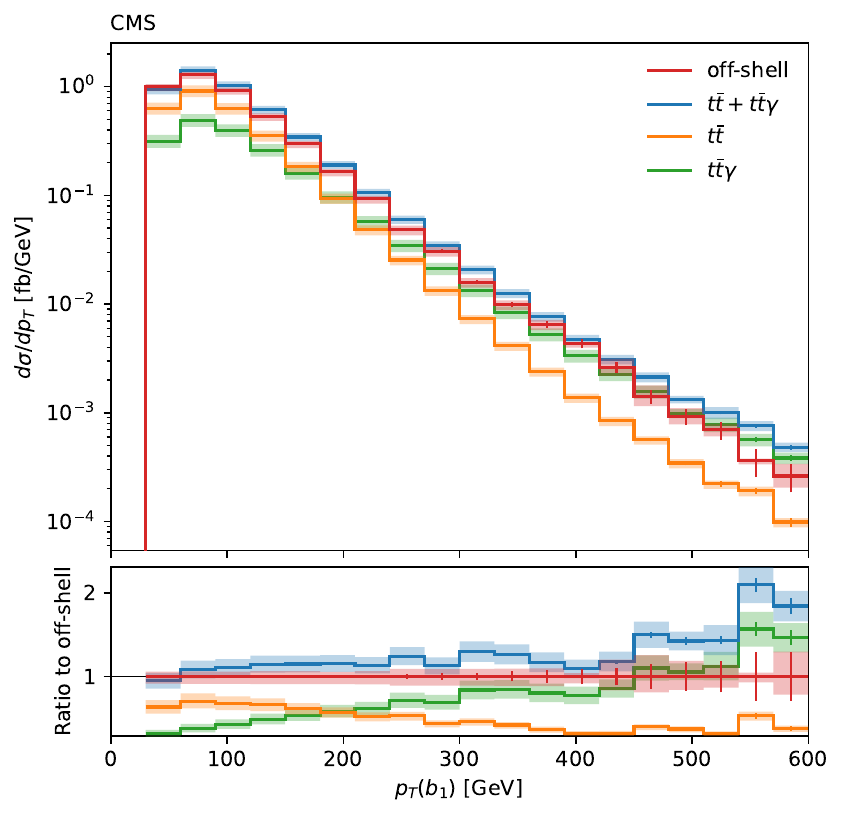}
\includegraphics[width=0.48\textwidth]{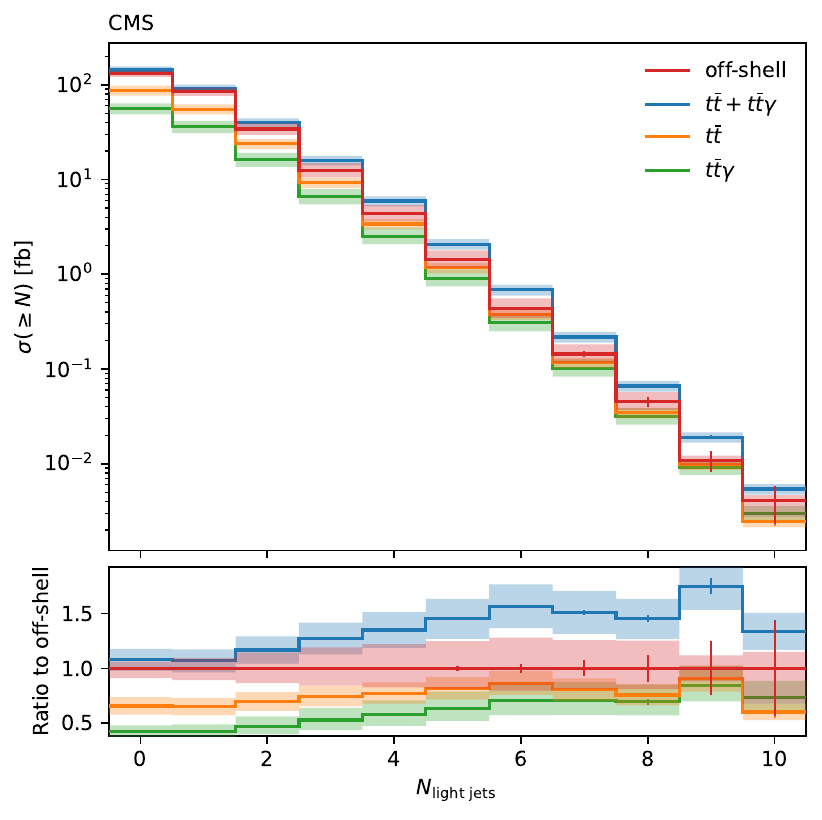}
\caption{Differential cross section distributions as a function of the
transverse momentum of the hardest $b$-jet (left) and inclusive light-jet
multiplicity (right). The uncertainty bands represent renormalization and factorization scale sensitivity as explained in the text.}
\label{fig:th_jets}
\end{figure*}

In the following, the differential cross section distributions are presented in
Figs.~\ref{fig:th_photon_1}--\ref{fig:th_jets}. Each distribution is shown as a
plot with two panels. In the upper panel absolute differential distributions
are shown for the full off-shell calculation in red and for the on-shell
approximation $t\bar{t}+t\bar{t}\gamma$ in blue. Furthermore, the individual
components for $t\bar{t}$ and $t\bar{t}\gamma$ are shown in orange and green,
respectively. In each case, the thick line represents the central theoretical
prediction, while the light-shaded band depicts the estimated residual
theoretical uncertainty. For the off-shell calculation, as well as for the
predictions for the individual $t\bar{t}$ and $t\bar{t}\gamma$ contributions
the theoretical uncertainty is estimated by the bin-by-bin envelope of the
seven-point scale variations. However, we want to stress that for the combined
$t\bar{t}+t\bar{t}\gamma$ prediction we do not compute the envelope of the
stacked theoretical predictions as is commonly done in the strict
NWA~\cite{Bevilacqua:2019quz}. Because of the essential role of the QED shower
in the $t\bar{t}$ contribution we have decided to estimate the uncertainty in
the following way: First, we symmetrize the uncertainties of the individual
envelopes for $t\bar{t}$ and $t\bar{t}\gamma$ by picking the maximum of binwise
fluctuation up or downwards. Afterwards, the uncertainties are added in
quadrature, which determines the shaded blue bands in our comparisons.
Finally, the bottom panel shows the same predictions and envelopes but
normalized to the central prediction of the full off-shell calculation.

We first examine observables related to the hard photon. On the left of
Fig.~\ref{fig:th_photon_1} the transverse momentum distribution of the isolated
photon is shown. First we notice that the estimated theoretical uncertainties
of the full off-shell and the $t\bar{t}+t\bar{t}\gamma$ predictions are
similar.  For the full off-shell calculation we find uncertainties of $\sim
6\%$ at the beginning that grow up to $15\%$ at the end of the plotted
spectrum, while for the on-shell approximation we find $10\%-15\%$
uncertainties in the same range. Remarkably, the on-shell and off-shell
predictions agree well with differences below $10\%$.  The largest deviations
are found for $p_T(\gamma) \lesssim 120$ GeV. The difference can be explained
by our crude QED shower approximation of radiative top-quark decays $t\to
Wb\gamma$. From the individual $t\bar{t}$ and $t\bar{t}\gamma$ predictions we
observe that $t\bar{t}$ dominates the low-energy part of the spectrum and
contributes nearly $75\%$ to the physical cross section and diminishes quickly
to only $20\%$ at $p_T(\gamma)\sim 120$ GeV.  Starting from $p_T(\gamma) \sim
150$ GeV the cross section distribution is entirely dominated by photon
radiation in the production process.

On the right of Fig.~\ref{fig:th_photon_1} the minimal $\Delta R$ separation
between the photon and $b$-jets is shown. The distribution is explicitly
defined through
\begin{equation}
 \Delta R(\gamma,b)_{\mathrm{min}} \equiv \mathrm{min} \{ \Delta R(\gamma,b_1), \ldots, \Delta R(\gamma, b_{N_b})\}\;,
 \label{eqn:dR_bA_min}
\end{equation}
where $N_b$ is the number of $b$-jets in a given event. For this distribution
we observe strong shape differences with up to $-40\%$ at the beginning of the
spectrum and $+20\%$ for $\Delta R \lesssim 3$. The predicted curves do not
agree within the estimated uncertainties which are between $8$--$25\%$ over the
entire range of the distribution. As in the case before, the shape differences
are driven by the $t\bar{t}$ contribution.  The main difference with respect to
the transverse momentum distribution is that in the case at hand, the
$t\bar{t}$ and $t\bar{t}\gamma$ contributions are equally important over the
entire range of the distribution. Therefore, a mismodeling in the $t\bar{t}$
contribution has a more severe impact on this observable. In particular, for
$\Delta R < 0.75$ the distribution probes quasi-collinear photon radiation from
$b$-quarks, which is not present in the QED shower approximation of the
$t\bar{t}$ process.

Next we turn to the minimal $\Delta R$ separation between the photon and the
leptons, as shown on the left of Fig.~\ref{fig:th_photon_2}. This observable is
defined analogously to Eq.~\eqref{eqn:dR_bA_min} but only applied to the
charged leptons in the event. Unlike the previous $\Delta
R(\gamma,b)_{\mathrm{min}}$ distribution the spectrum of $\Delta
R(\gamma,\ell)_{\mathrm{min}}$ is compressed towards small values of $\Delta
R$, which is therefore dominated by collinear photon radiation from the
leptons. Overall, the shape differences between the full off-shell prediction
and the on-shell approximation 
are nearly covered by the theoretical uncertainty bands which are of the order
of $10\%$ at the beginning and up to $50\%$ at the end of the spectrum. As
before, the shape differences for $\Delta R \lesssim 1.5$ are driven by the
$t\bar{t}$ contribution.
As the last photon observable we consider the $\Delta R$ separation between the
photon and leading light jet, as depicted in Fig.~\ref{fig:th_photon_2}.  Here,
the shapes differ by at most $15\%$, which is entirely covered by equally large
uncertainty bands. Nonetheless, the on-shell approximation actually gives us an
insight into the population of the different phase space regions of this
observable. Unlike $\Delta R(\gamma,b)_{\mathrm{min}}$ and $\Delta
R(\gamma,\ell)_{\mathrm{min}}$ the $t\bar{t}$ contribution dominates most of
the spectrum for values of $\Delta R \gtrsim 1$.  
In the $t\bar{t}$ process the photon originates in the top-quark decays through the QED shower, which makes
the photon much softer and collinear to leptons. This is supported by the
previously discussed $p_T(\gamma)$ and $\Delta R(\gamma,\ell)_{\mathrm{min}}$
spectra, where $t\bar{t}$ dominates the beginning of the spectra. In $t\bar{t}$
the hardest light jet originates in the production part of the
$t\bar{t}$-system, therefore the jet recoils against all decay products. As the
photon mostly follows the direction of the decay products it is natural that
the process populates the spectrum mostly at $\Delta R(\gamma,j_1) \sim \pi$,
as by momentum conservation $\Delta \Phi(j_1,t\bar{t}) = \pi$ in the production
process.
In contrast, for $t\bar{t}\gamma$ the photon and the hardest jet originate both
in the production process. Consequently, the photon is typically much harder
than in the decay process, see for instance the $p_T(\gamma)$ spectrum.
Therefore, the jet alone does not need to recoil against the $t\bar{t}$-pair,
and the $\Delta R(\gamma,j_1) \sim \pi$ contribution is washed out.  Furthermore, in the
$t\bar{t}\gamma$ production process, the photon can be emitted from the
$q\bar{q}$ initial state as well as from the final state quark in the $qg \to
t\bar{t}q\gamma$ process. Both cases are collinearly enhanced for small $\Delta
R \lesssim 1$ and only the isolation procedure removes the actual collinear
singularity, which explains why $t\bar{t}\gamma$ dominates the beginning of the
spectrum.

Let us now turn the discussion to leptonic observables. On the left of
Fig.~\ref{fig:th_lepton_1} the transverse momentum of the hardest charged
lepton is shown, while on the right the azimuthal angle between the two charged
leptons is depicted. Surprisingly, both observables are reproduced very well by
the on-shell approximation, with differences below $10\%$ in the bulk of the
distributions. Only for the beginning of the spectrum of $p_T(\ell_1)$
are there differences as large as $20\%$. However, in this region the crude QED
shower approximation of the $t\bar{t}$ process dominates again, as the photon
is necessarily radiated from leptons making them softer as compared to the
$t\bar{t}\gamma$ contribution. For the transverse momentum of the hardest
charged lepton the $t\bar{t}\gamma$ process starts to dominate the differential
cross section for $p_T(\ell_1)\gtrsim 125$ GeV, while the azimuthal angle
$\Delta\Phi(\ell, \ell)$ is dominated by $t\bar{t}$ over the entire range of the
distribution.

For the invariant mass of the two charged leptons $M_{\ell\ell}$, as shown on
the left of Fig.~\ref{fig:th_lepton_2}, we find similar observations as in
the case of the $p_T(\ell_1)$ spectrum. We do not observe significant shape
differences between the off-shell and on-shell calculations, except in the very
first few bins, which again are dominated by $t\bar{t}$.

Finally, we turn to hadronic observables, where we generally find larger
differences between the full off-shell and on-shell predictions.  On the right
of Fig.~\ref{fig:th_lepton_2} the transverse momentum of the hardest light
jet is shown. The shapes of the predicted spectrum differ so strongly that even
within the estimated significant theoretical uncertainties they do not agree
with each other. For $p_T(j_1) \lesssim 150$ GeV shape differences are below
$20\%$ but they diverge quickly up to $150\%$ at the end of the plotted
spectrum. The difference is clearly driven by the $t\bar{t}\gamma$ process,
which shows a much harder transverse momentum spectrum than the off-shell
calculation. 

Similarly, for the transverse momentum of the hardest $b$-jet and the cross
section as a function of the inclusive light-jet multiplicity, both shown in
Fig.~\ref{fig:th_jets}, we observe that the $t\bar{t}\gamma$ process generates
much harder spectra than the full off-shell calculation. For instance, for
$p_T(b_1)$ the on-shell prediction outgrows the full off-shell calculation by
up to $50\%$ at around $500$ GeV. For the inclusive light-jet multiplicity
we find that for zero additional jets the on-shell calculation predicts an
$8\%$ larger cross section, which steadily grows up to $+45\%$ for eight and
more jets.

\section{Comparison with ATLAS and CMS measurements}
\label{sec:data}
In this section, we present a comparison of both the on-shell and full
off-shell calculations to the latest measurements of $\ttA$ by the ATLAS and
CMS experiments~\cite{ATLAS:2024hmk, CMS:2025zbe}. We start by presenting a
comparison of on-shell and off-shell fiducial total cross section predictions
to both experimental measurements, and then continue with a detailed comparison
of the differential distributions for both theoretical predictions to data.

\subsection{Fiducial cross sections}
\label{sec:xsec}
\begin{table*}[htb]
\begin{ruledtabular}
\begin{tabular}{lcc}
 & ATLAS & CMS \\
\hline
off-shell & $93.1^{+5.1}_{-8.1}~\mathrm{fb}$ & $132.8^{+8.1}_{-11.9}~\mathrm{fb}$ \\
on-shell $t\bar t$ & $49.9^{+6.1}_{-5.9}~\mathrm{fb}$ & $87.1^{+10.8}_{-10.4}~\mathrm{fb}$ \\
on-shell $\ttA$ & $41.0^{+5.6}_{-5.1}~\mathrm{fb}$ & $55.9^{+7.8}_{-7.1}~\mathrm{fb}$ \\
on-shell $t\bar t+\ttA$ & $90.9\pm 8.3~\mathrm{fb}$ & $143.0\pm 13.3~\mathrm{fb}$ \\
\hline
data & $116.1\pm 1.7 (\mathrm{stat})^{+8.0}_{-7.6} (\mathrm{syst})~\mathrm{fb}$ & $137\pm 3\,(\mathrm{stat})\pm 7\,(\mathrm{syst})~\mathrm{fb}$ \\
\end{tabular}
\end{ruledtabular}
\caption{Theoretical predictions for the $pp\rightarrow
\ell^+\nu_\ell\ell^{\prime -}\bar{\nu}_{\ell^\prime}b\bar{b}\gamma$
($\ell,\ell^\prime=e,\mu,\tau$) cross sections in the
ATLAS~\cite{ATLAS:2024hmk, ATLAS:hepdata146899} and CMS~\cite{CMS:2025zbe,
CMS:hepdata157848} fiducial volumes. Theory uncertainties are from a
seven-point scale variation. In the on-shell case, the uncertainties of the two
samples are added in quadrature. Values indicated as \textit{data} are the
measured $\ttA$ (production and decay) fiducial cross sections in the dilepton
channel, as reported in Refs.~\cite{ATLAS:2024hmk, CMS:2025zbe}.}
\label{tab:xsec}
\end{table*}
In Table~\ref{tab:xsec} we present the fiducial cross sections for the
individual theoretical predictions as well as for the experimental
measurements. Within each fiducial volume the off-shell prediction and the sum
of the on-shell $t\bar t$ and $\ttA$ samples agree within $2\%$ (ATLAS) and
$8\%$ (CMS), well inside the scale uncertainties of the off-shell calculation.
We also note that the contribution of photon emissions in the top-quark decays
accounts for $55\%$ for ATLAS and $61\%$ for CMS of the total on-shell
prediction. This exemplifies that the $pp\to t\bar{t}$ production process
followed by radiative decays $t\to Wb\gamma$ is essential for an accurate
description of the fiducial phase space volumes. While the full off-shell
calculation agrees within $3\%$ with the CMS measurement, we observe that the
same prediction in the ATLAS fiducial volume is $20\%$ lower than the
measurement. As we discuss in Sec.~\ref{sec:atlas-comp}, this difference is
predominantly independent of the kinematics and amounts approximately to a
constant offset in the normalization of the differential distributions.
\subsection{Comparison with ATLAS}
\label{sec:atlas-comp}
\begin{figure*}[htbp]
\includegraphics[width=0.48\textwidth]{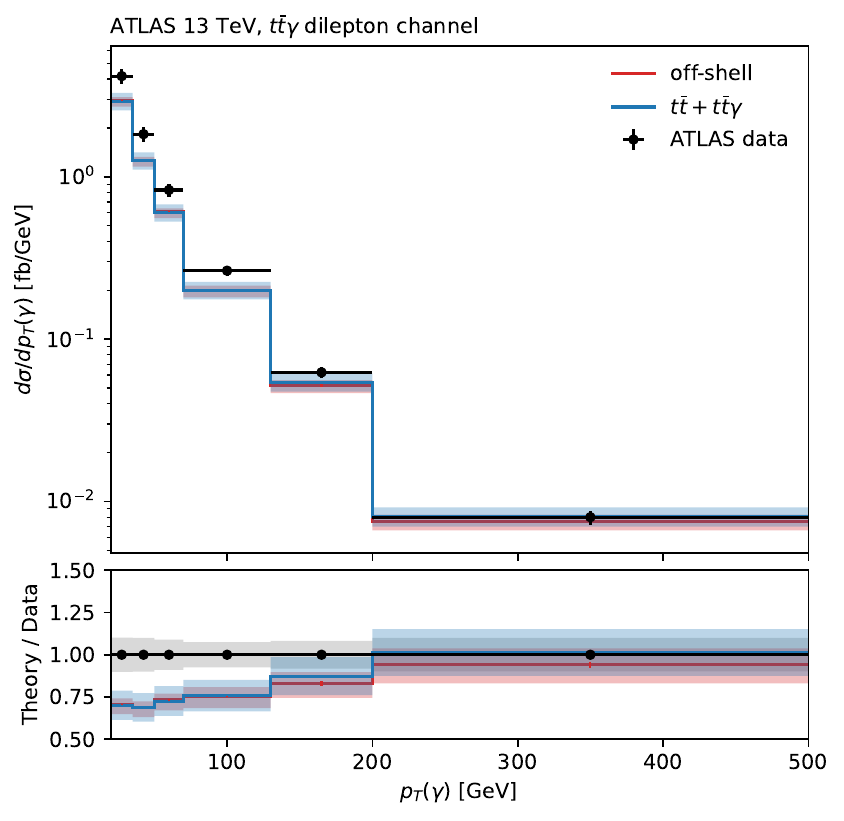}
\includegraphics[width=0.48\textwidth]{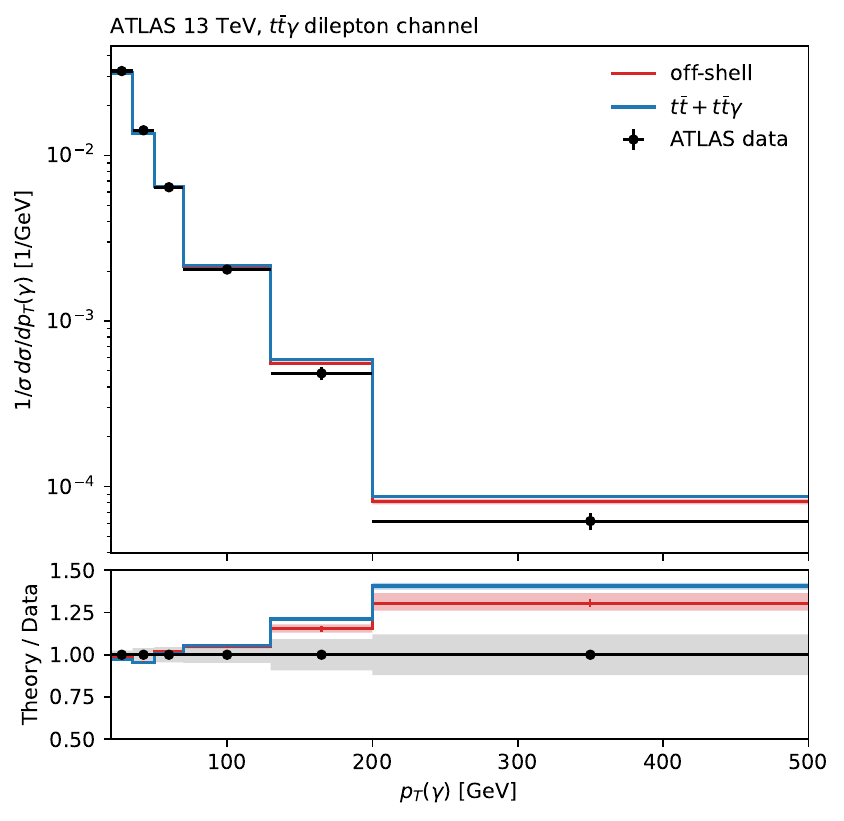}\\
\includegraphics[width=0.48\textwidth]{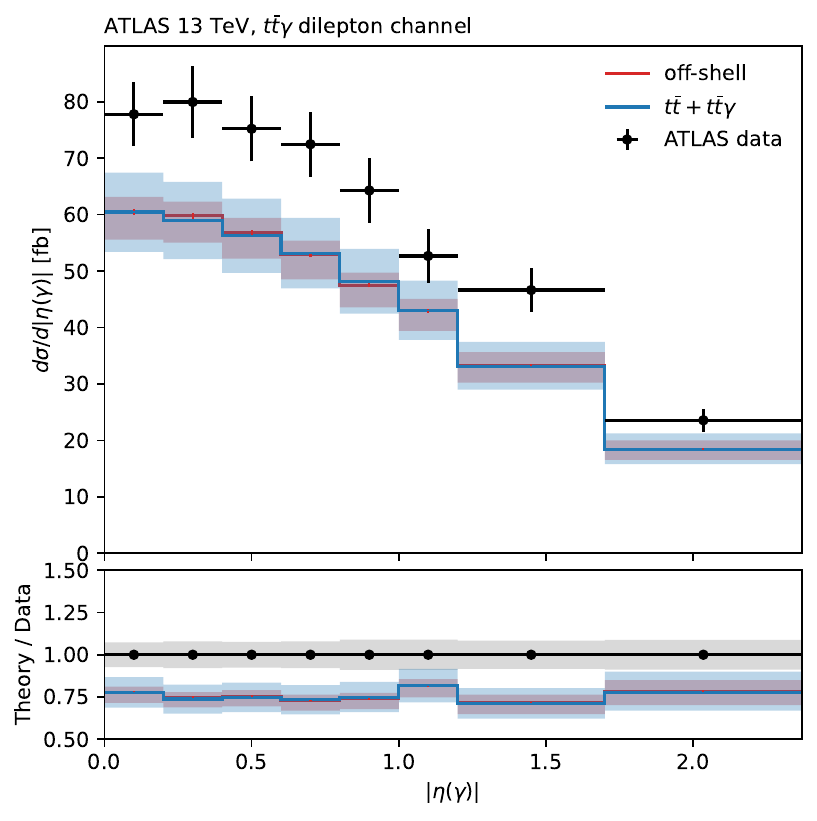}
\includegraphics[width=0.48\textwidth]{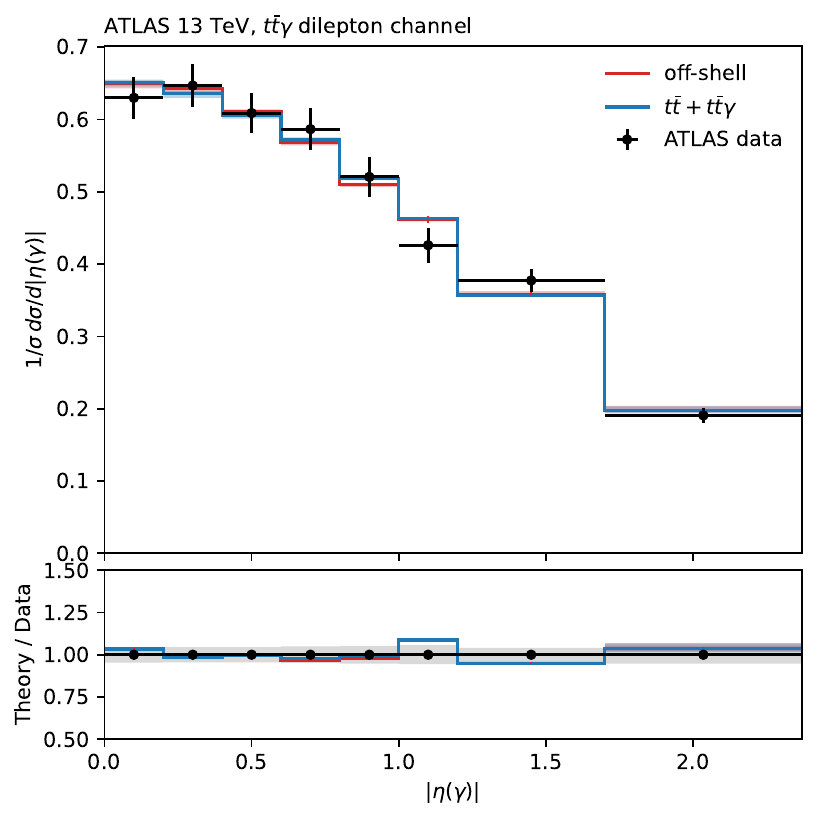}\\
\caption{Differential cross section distributions for the transverse momentum
(top) and the absolute pseudorapidity (bottom) of the photon. For each observable, the l.h.s. plot represents the differential cross sections while the r.h.s. plot shows the same distributions normalized to the corresponding total cross sections.
The theory uncertainty bands represent renormalization and factorization scale sensitivity as explained in the text. The data are taken from the ATLAS measurement~\cite{ATLAS:2024hmk, ATLAS:hepdata146899}.}
\label{fig:atlas_1}
\end{figure*}

\begin{figure*}[htbp]
\includegraphics[width=0.48\textwidth]{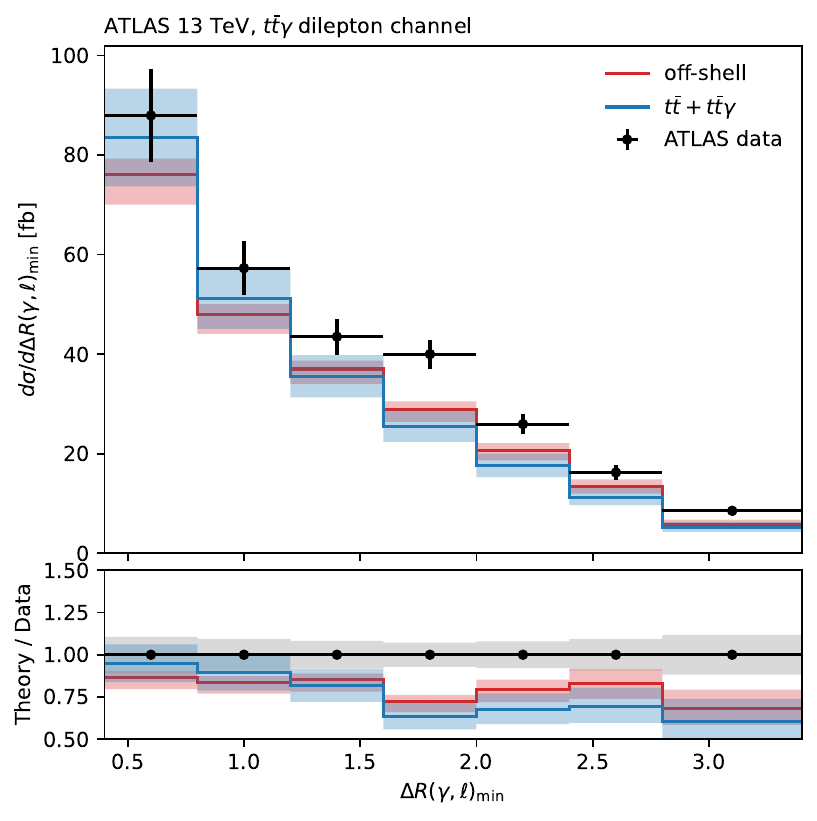}
\includegraphics[width=0.48\textwidth]{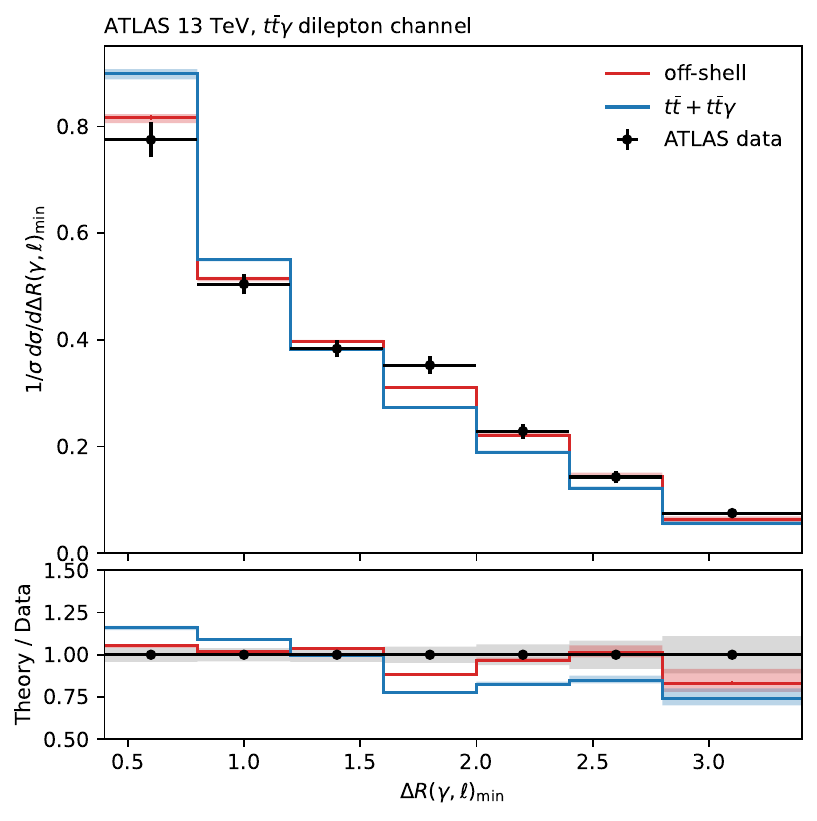}\\
\includegraphics[width=0.48\textwidth]{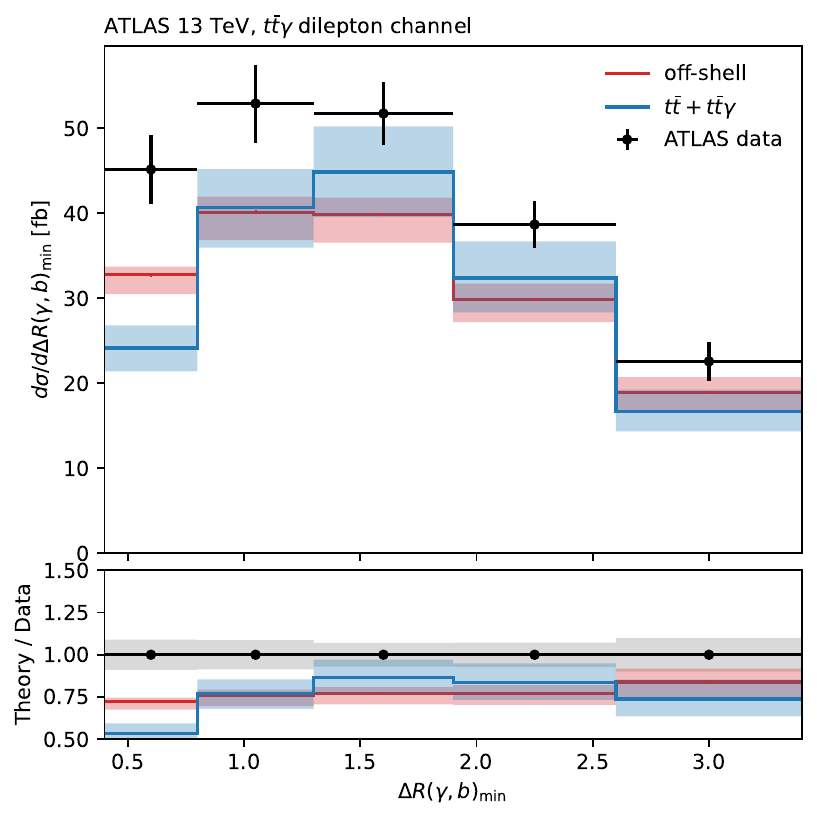}
\includegraphics[width=0.48\textwidth]{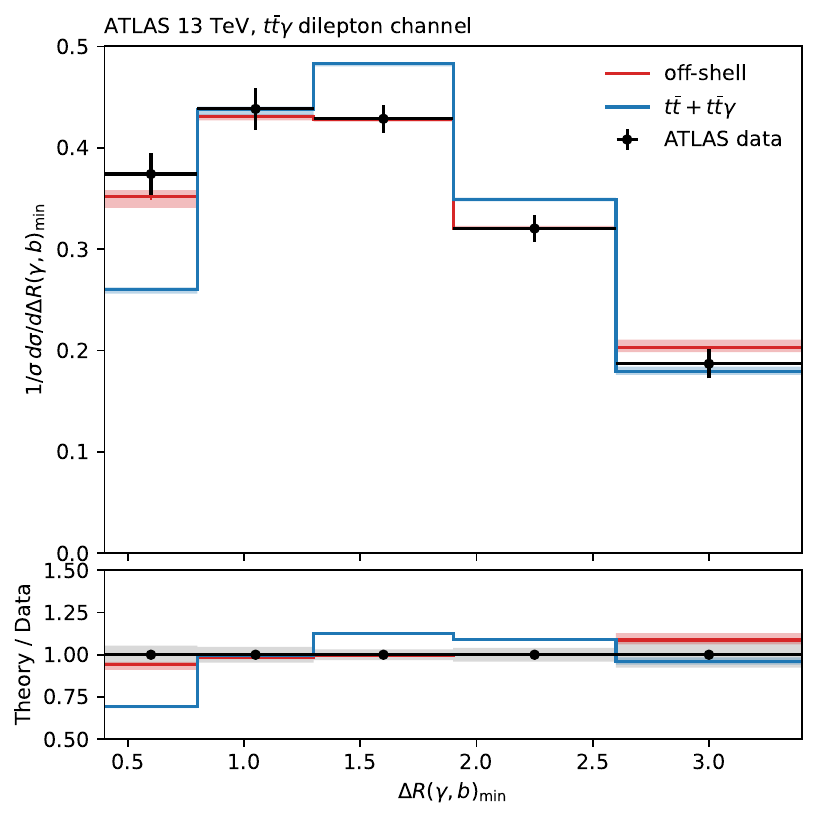}
\caption{Differential cross section distributions for the minimal $\Delta R$
separation between the photon and the charged leptons (top) and between the
photon and $b$-jets (bottom). For each observable, the l.h.s. plot represents the differential cross sections while the r.h.s. plot shows the same distributions normalized to the corresponding total cross sections. The theory uncertainty bands represent renormalization and factorization scale sensitivity as explained in the text. The data are taken from the ATLAS measurement~\cite{ATLAS:2024hmk, ATLAS:hepdata146899}.}
\label{fig:atlas_2}
\end{figure*}

\begin{figure*}[htbp]
\includegraphics[width=0.48\textwidth]{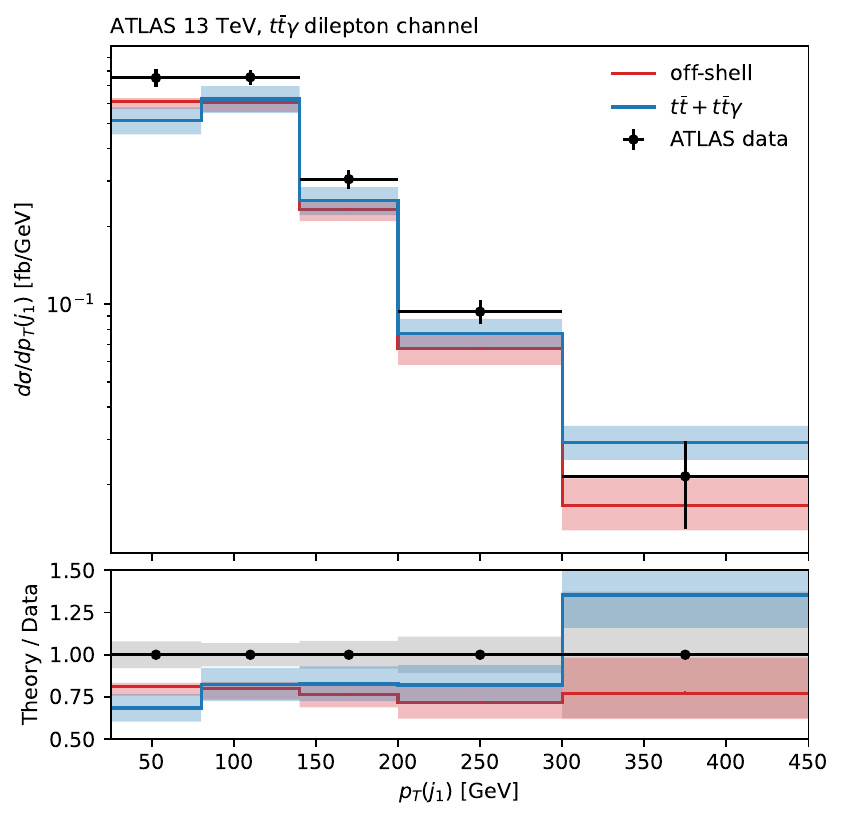}
\includegraphics[width=0.48\textwidth]{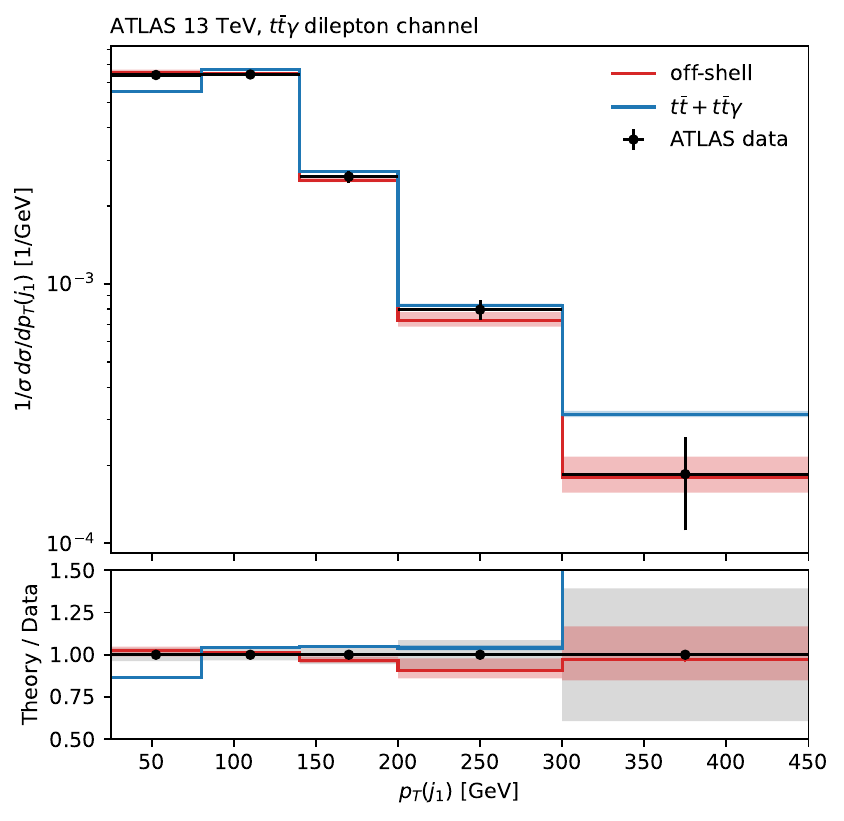}\\
\includegraphics[width=0.48\textwidth]{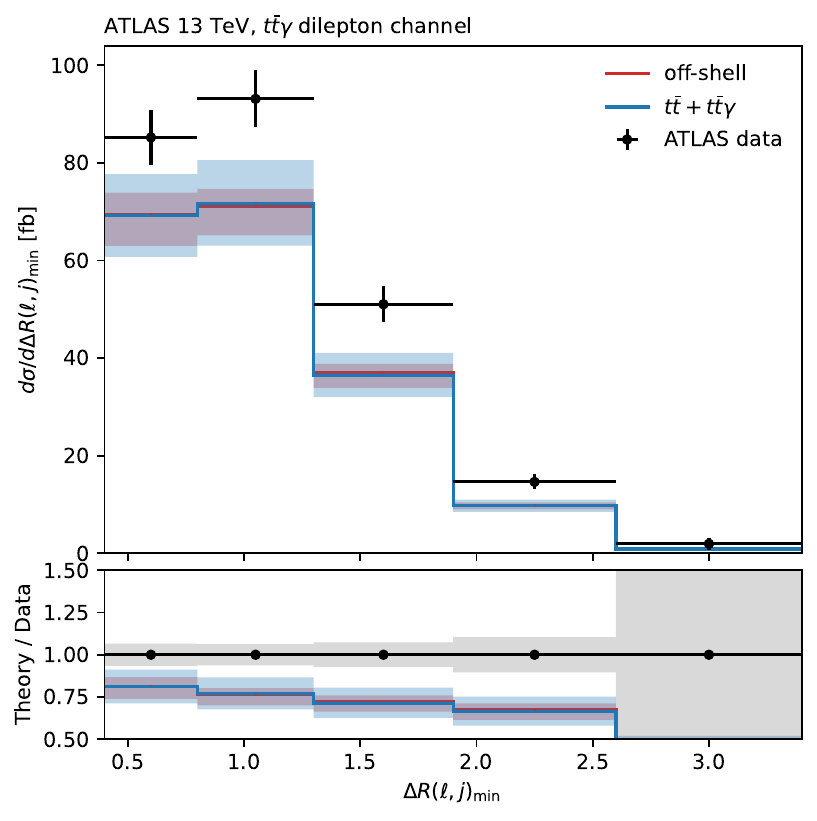}
\includegraphics[width=0.48\textwidth]{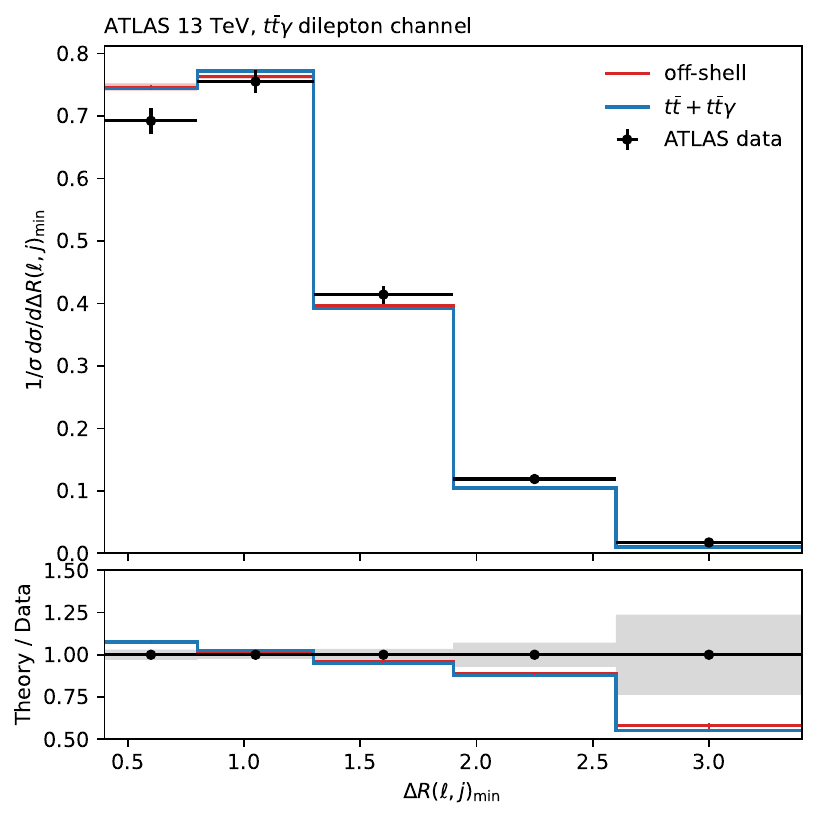}
\caption{Differential cross section distributions for the transverse momentum
of the hardest jet (top) and minimal $\Delta R$ separation between jets and the
charged leptons (bottom). Jets do not distinguish between light or $b$-jets.
For each observable, the l.h.s. plot represents the differential cross sections while the r.h.s. plot shows the same distributions normalized to the corresponding total cross sections. The theory uncertainty bands represent renormalization and factorization scale sensitivity as explained in the text. The data are taken from the ATLAS measurement~\cite{ATLAS:2024hmk,
ATLAS:hepdata146899}.}
\label{fig:atlas_3}
\end{figure*}

\begin{figure*}[htbp]
\includegraphics[width=0.48\textwidth]{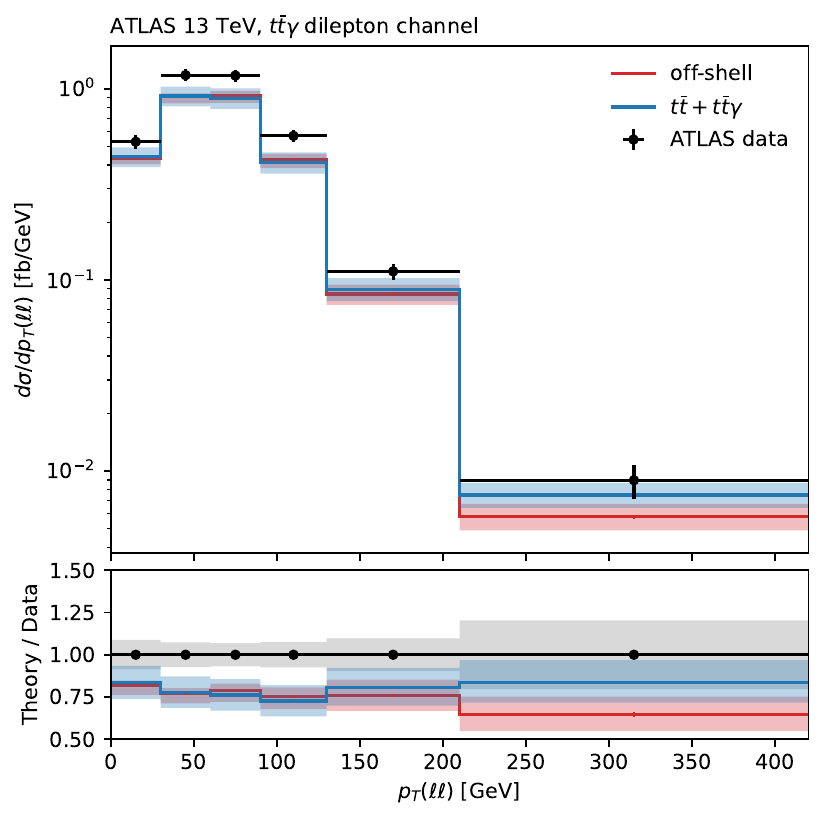}
\includegraphics[width=0.48\textwidth]{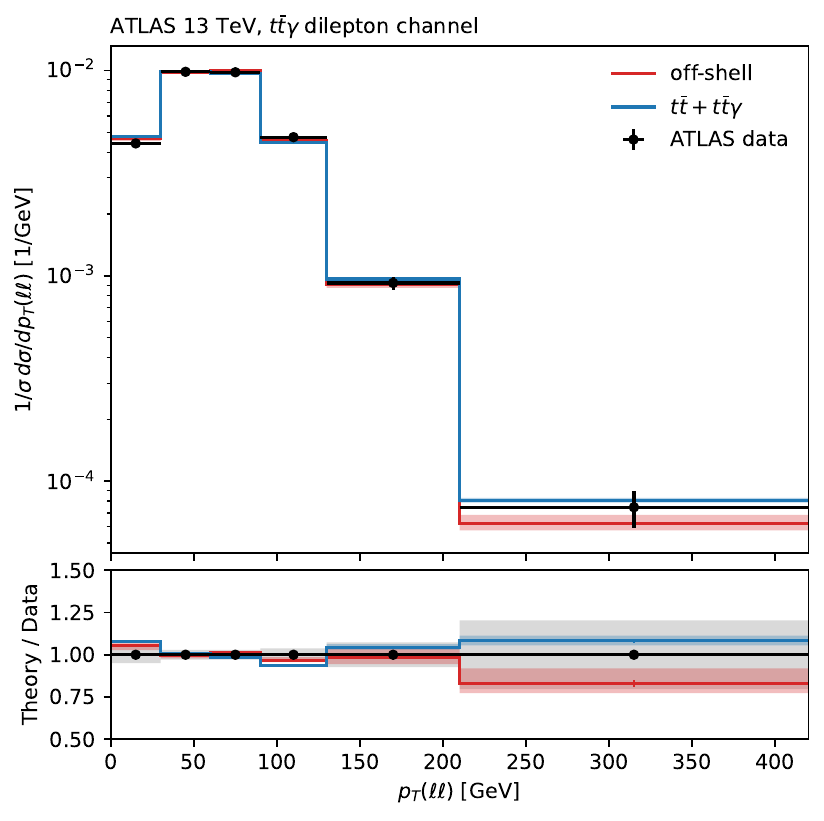}
\includegraphics[width=0.48\textwidth]{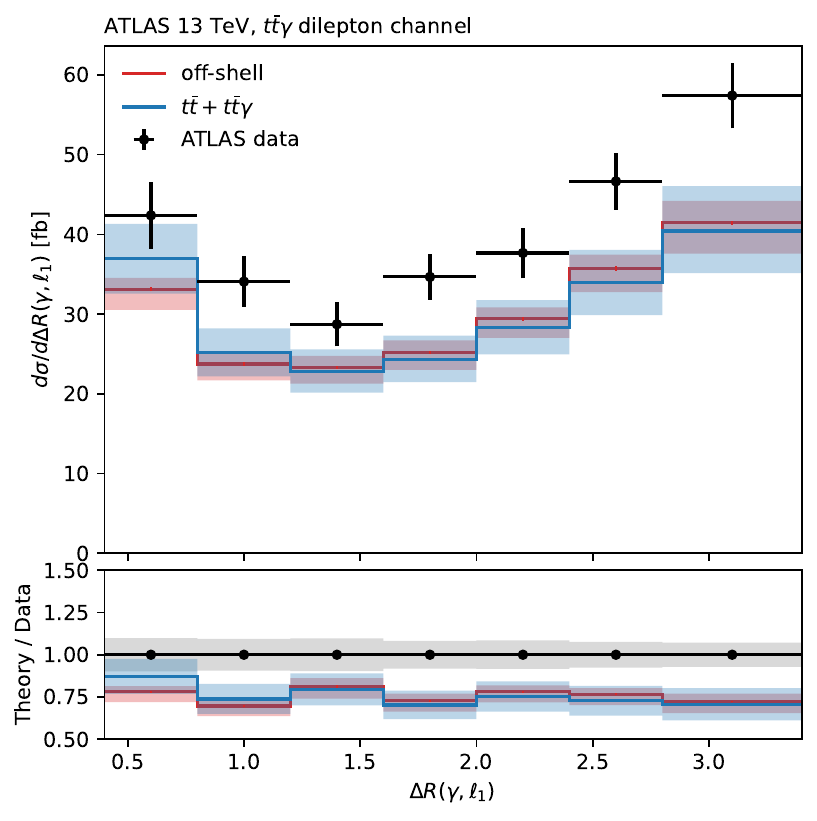}
\includegraphics[width=0.48\textwidth]{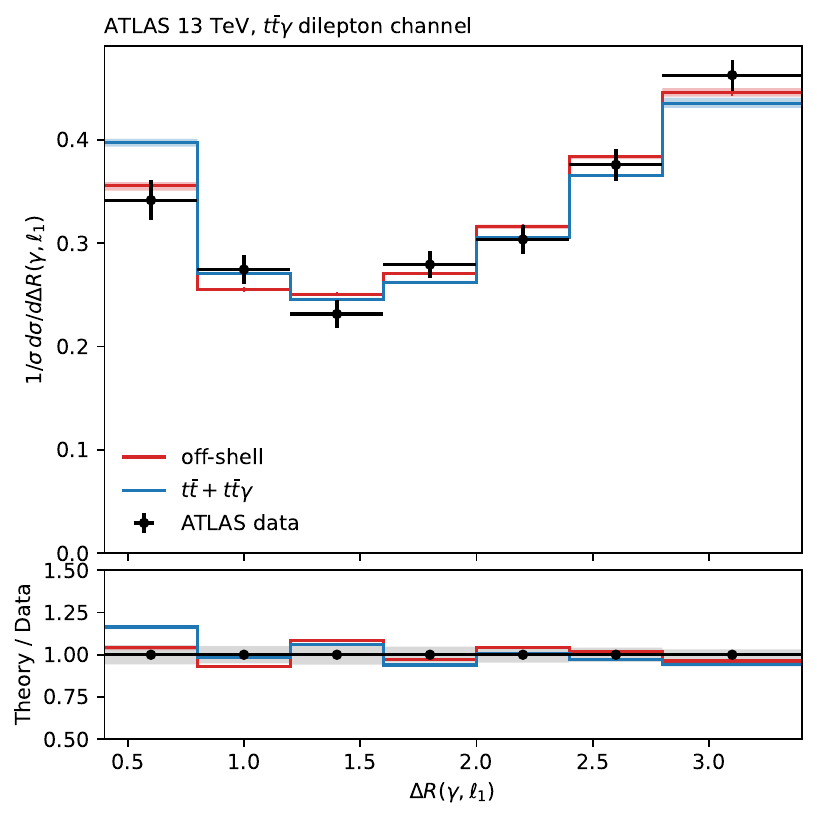}
\caption{Differential cross section distributions for the transverse momentum
of the dilepton system (top) and the $\Delta R$ separation between the photon
and the hardest charged lepton (bottom). For each observable, the l.h.s. plot represents the differential cross sections while the r.h.s. plot shows the same distributions normalized to the corresponding total cross sections.
The theory uncertainty bands represent renormalization and factorization scale sensitivity as explained in the text. The data are taken from the ATLAS
measurement~\cite{ATLAS:2024hmk, ATLAS:hepdata146899}.}
\label{fig:atlas_4}
\end{figure*}

\begin{figure*}[htbp]
\includegraphics[width=0.48\textwidth]{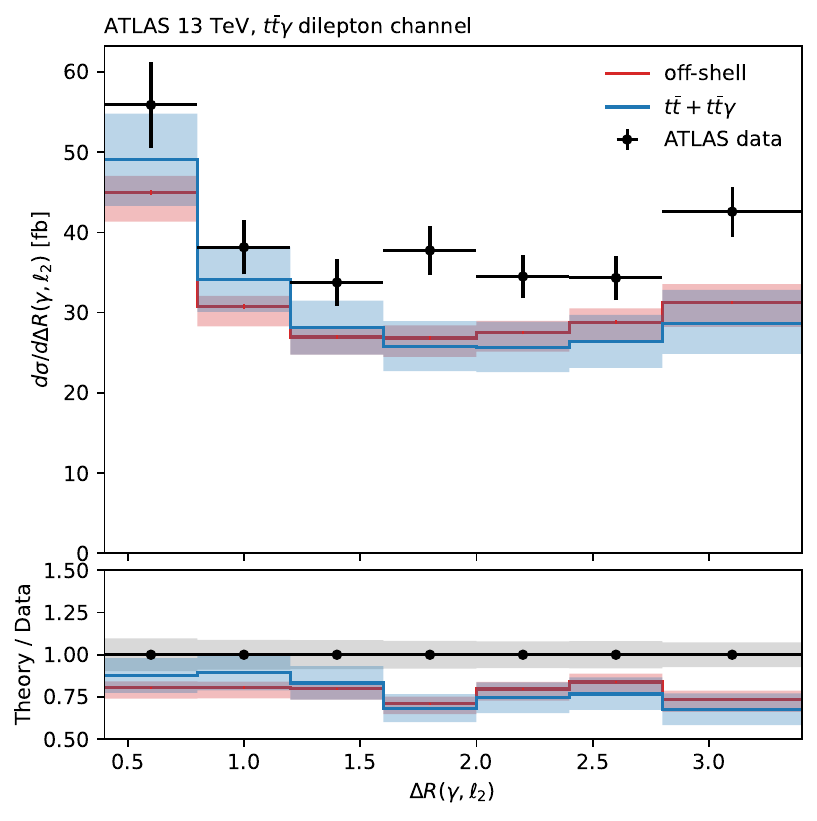}
\includegraphics[width=0.48\textwidth]{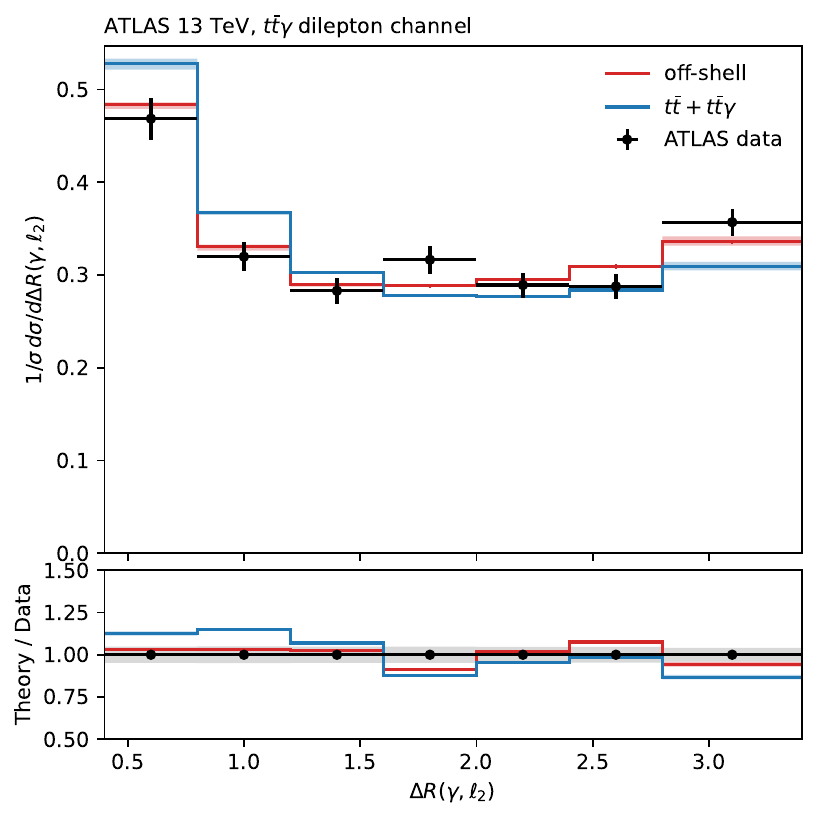}\\
\includegraphics[width=0.48\textwidth]{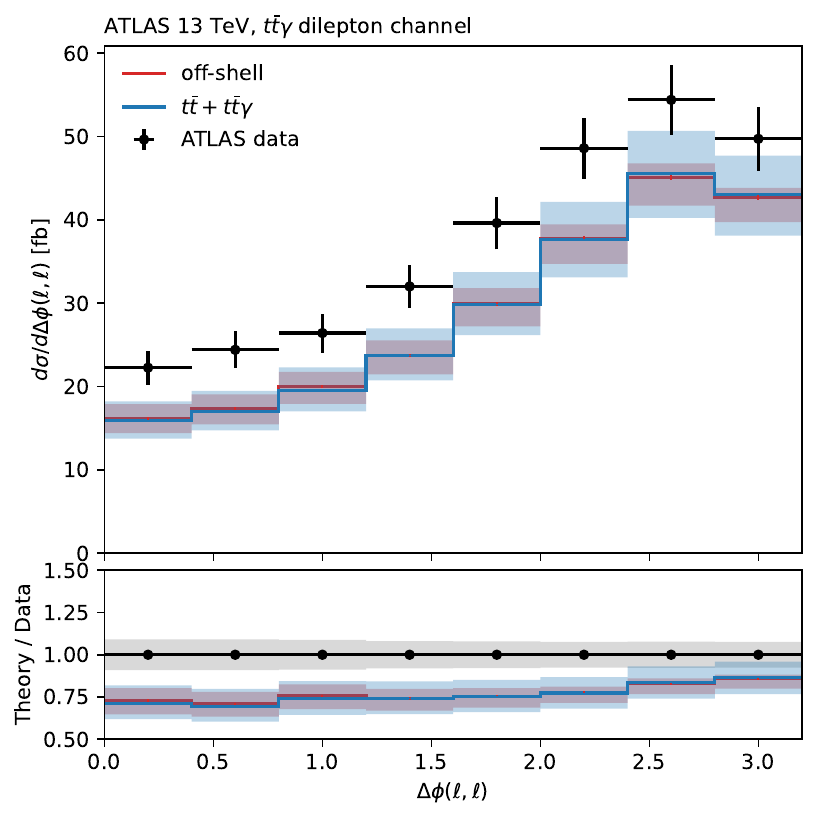}
\includegraphics[width=0.48\textwidth]{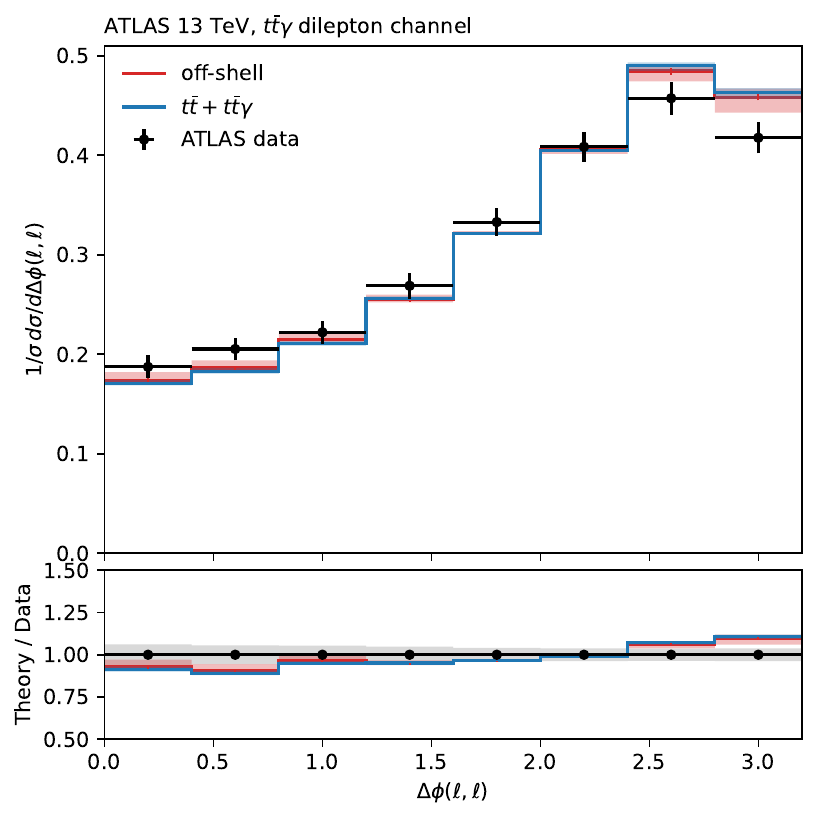}
\caption{Differential cross section distributions for the $\Delta R$ separation
between the photon and the second hardest charged lepton (top) and the
azimuthal-angle difference $\Delta \Phi$ between charged leptons (bottom). For each observable, the l.h.s. plot represents the differential cross sections while the r.h.s. plot shows the same distributions normalized to the corresponding total cross sections. The theory uncertainty bands represent renormalization and factorization scale sensitivity as explained in the text. The data are taken from the ATLAS measurement~\cite{ATLAS:2024hmk,
ATLAS:hepdata146899}.}
\label{fig:atlas_5}
\end{figure*}

\begin{figure*}[htbp]
\includegraphics[width=0.48\textwidth]{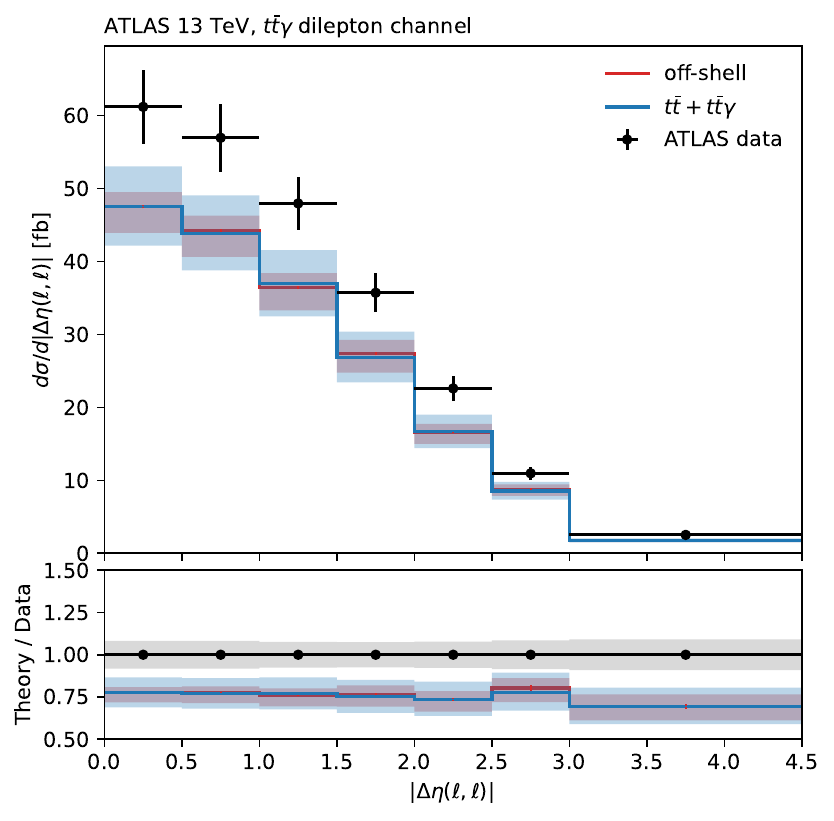}
\includegraphics[width=0.48\textwidth]{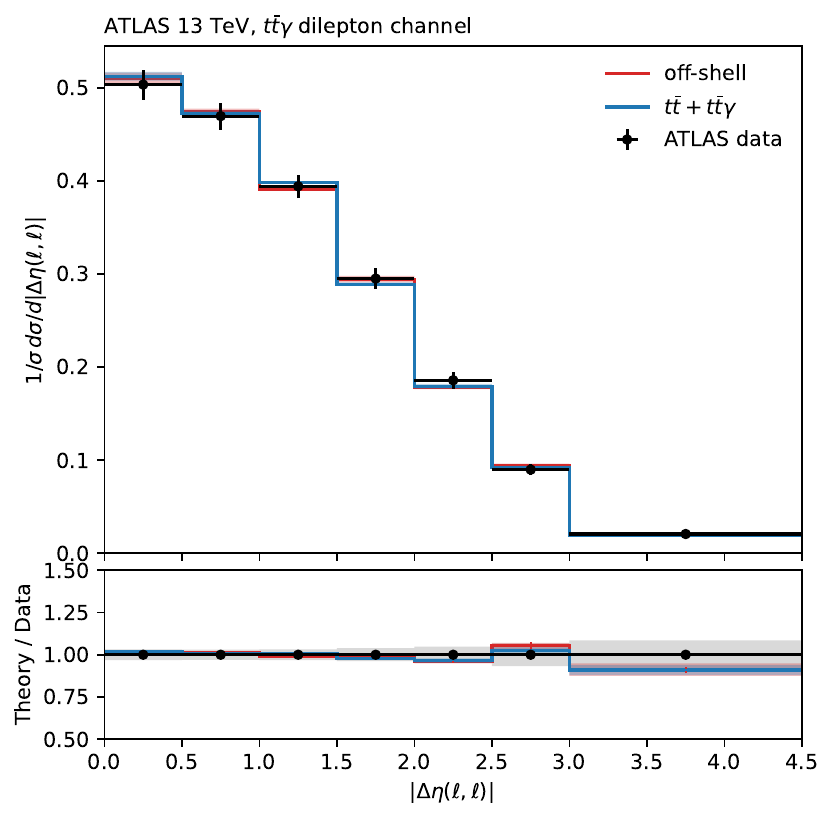}
\caption{Differential cross section distributions for the difference in
pseudorapidity $\Delta\eta$ between charged leptons. For each observable, the l.h.s. plot represents the differential cross sections while the r.h.s. plot shows the same distributions normalized to the corresponding total cross sections.
The theory uncertainty bands represent renormalization and factorization scale sensitivity as explained in the text. The data are taken from the ATLAS measurement~\cite{ATLAS:2024hmk, ATLAS:hepdata146899}.}
\label{fig:atlas_6}
\end{figure*}

In Figs.~\ref{fig:atlas_1}--\ref{fig:atlas_6} we present the comparison of our
theoretical predictions with differential cross section distributions measured
by ATLAS in the dilepton channel. 

The absolute and normalized distribution of the transverse momentum of the hard
photon are shown in the top row of Fig.~\ref{fig:atlas_1}. While the off-shell
and the on-shell predictions agree within their uncertainty bands, both
predictions show significant shape differences. For the absolute distribution,
we observe that the ATLAS data are up to $30\%$ higher than the theoretical
predictions. A similar effect has been observed in Ref.~\cite{ATLAS:2020yrp},
which shares a large part of the ATLAS data set.  However, after normalizing
the distribution to unity it is clear that the shape of the distribution in the
beginning of the spectrum is described well and shows that the ATLAS spectrum
is softer than the theoretical predictions.
The pseudorapidity distribution of the photon is shown on the bottom row of
Fig.~\ref{fig:atlas_1}. This distribution clearly shows that the disagreement
between data and theoretical predictions is a global rescaling factor, as both
predictions match the shape of the data over the entire plotted range. However,
the absolute predictions are $25\%$ lower, and both off-shell and on-shell
predictions describe the distribution equally well. 

Next, we turn to the $\Delta R(\gamma,\ell)_{\mathrm{min}}$ and $\Delta
R(\gamma,b)_{\mathrm{min}}$ distributions shown in the top and bottom row of
Fig.~\ref{fig:atlas_2}, respectively. As discussed in
Sec.~\ref{sec:theory-comp} both observables are dominated by collinear photon
radiation with respect to leptons and $b$-jets, and small shape differences
between the full off-shell and the on-shell predictions can be observed. When
comparing to experimental data, we find that for both observables the full
off-shell calculation describes the shape of the measured distribution
significantly better, which stresses the need for full off-shell
predictions at NLO QCD accuracy.

Fig.~\ref{fig:atlas_3} shows the differential distributions for the transverse
momentum of the hardest jet (light or $b$-jet), as well as the minimal $\Delta
R$ separation between the jets and the charged leptons. For the transverse
momentum distribution, we find as before that the high-energy tail is poorly
described in the case of the on-shell calculation. On the other hand, the full
off-shell prediction gives an excellent description of the shape over the
entire range.
For the minimum separation between the leptons and jets $\Delta R (\ell,
j)_{\mathrm{min}}$ we find a moderate shape difference between both theory
predictions and the experimental data. The same behavior can be found in the
simulations from ATLAS~\cite{ATLAS:2024hmk} and therefore points to the fact
that the difference most likely does not stem from the modeling of the $\ttA$
process in the first place.

Let us now turn to the transverse momentum of the dilepton system,
$p_T(\ell\ell)$ as shown in the top row of Fig.~\ref{fig:atlas_4}. After
accounting for an overall normalization factor both theoretical predictions
agree with the shape of the measured distribution within their uncertainties.

Finally, the bottom row of Fig.~\ref{fig:atlas_4} and Figs.~\ref{fig:atlas_5}
and~\ref{fig:atlas_6} show the remaining lepton angular observables: the
angular separations between the photon and the leading and sub-leading leptons
$\Delta R (\gamma, \ell_1)$ and  $\Delta R (\gamma, \ell_2)$, the absolute
value of the pseudorapidity difference between the leptons $|\Delta \eta(\ell,
\ell)|$, and the azimuthal angle between the leptons
$\Delta\Phi(\ell, \ell)$. All observables show good agreement with the
experimental data. Of note, there is a small shape difference between both
theory calculations and the data for {$\Delta\Phi(\ell, \ell)$ as can be seen
in the normalized plot, where the data have an overall flatter distribution.
However, it is known from $t\bar{t}$ studies~\cite{Behring:2019iiv} that the
shape of the $\Delta\Phi(\ell,\ell)$ spectrum is sensitive to higher-order
corrections due to hard radiation.
\subsection{Comparison with CMS}
\label{sec:cms-comp}
In Figs.~\ref{fig:cms_1} and \ref{fig:cms_2} we present a comparison of three
differential observables measured by CMS, namely $p_T(\gamma)$, $p_T(\ell_1)$
and $\Delta\Phi(\ell,\ell)$. Overall we find a much better agreement for all
three observables in shape and normalization as compared to ATLAS. 

\begin{figure*}[htbp]
\includegraphics[width=0.48\textwidth]{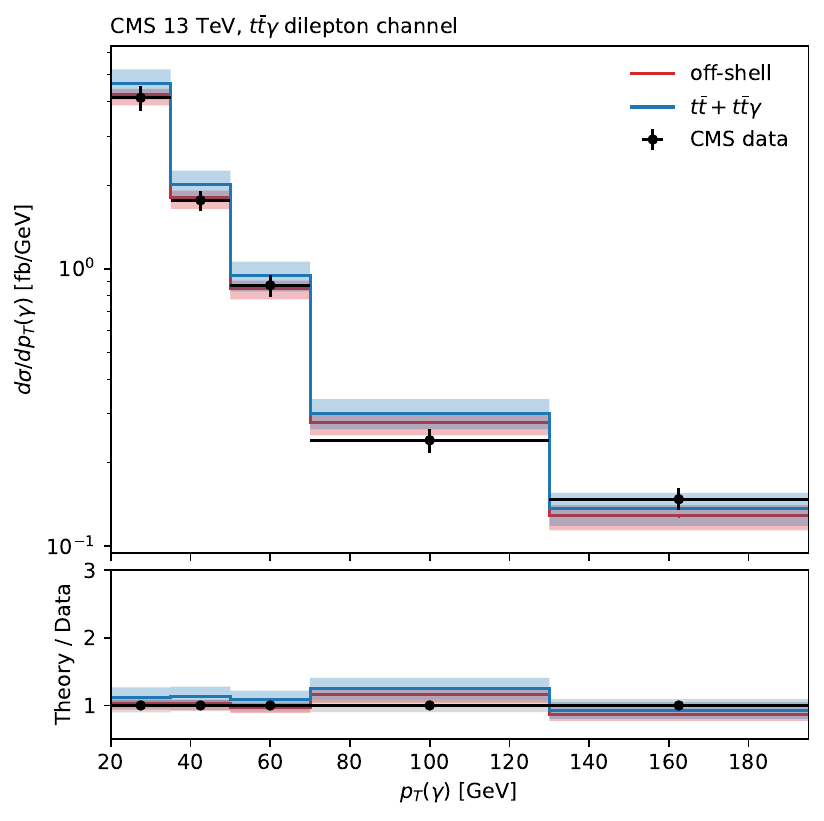}
\includegraphics[width=0.48\textwidth]{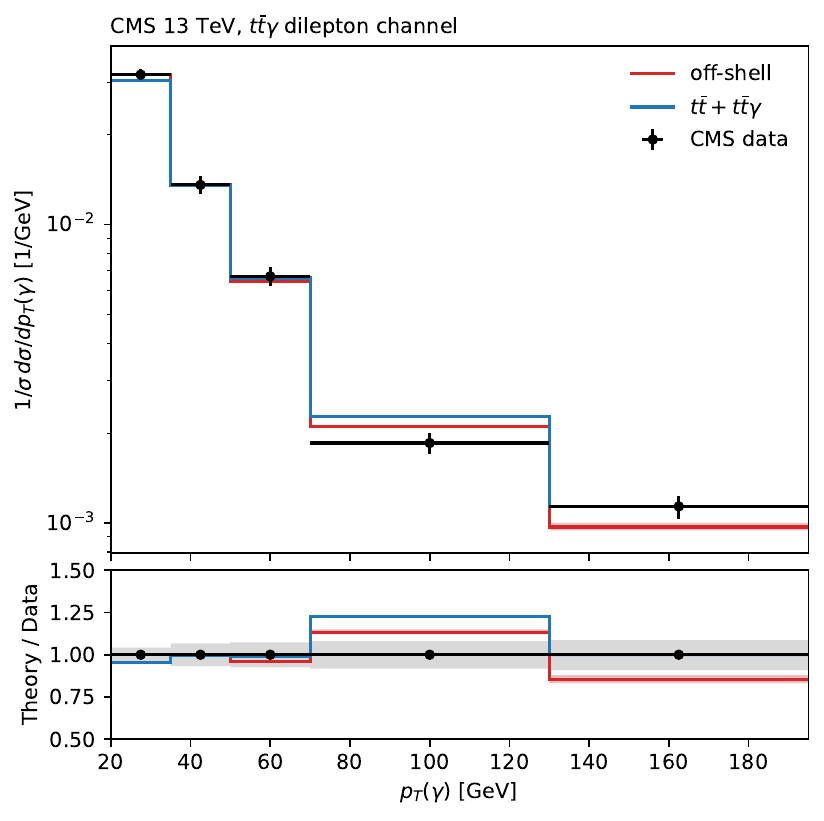}\\
\includegraphics[width=0.48\textwidth]{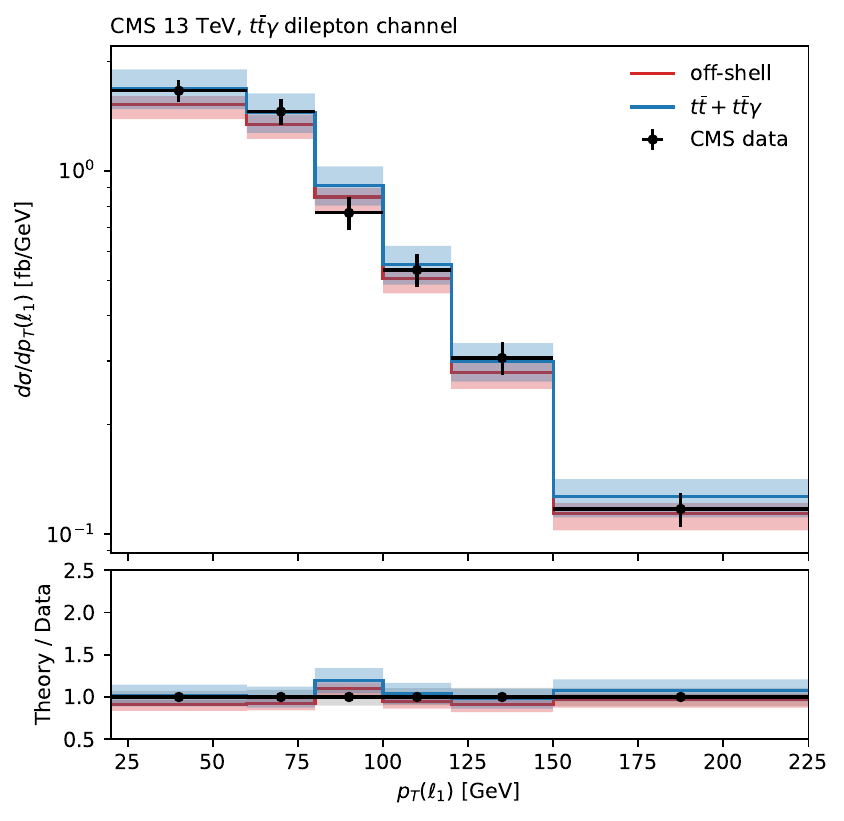}
\includegraphics[width=0.48\textwidth]{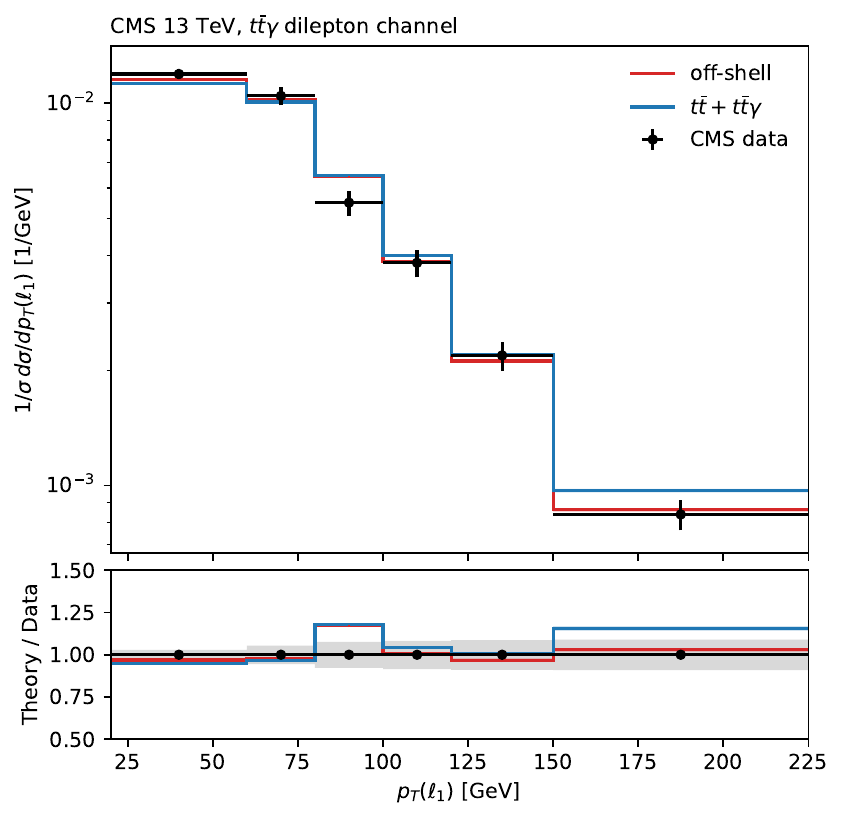}
\caption{Differential cross section distributions for the transverse momentum
of the hard photon (top) and hardest charged lepton (bottom). For each observable, the l.h.s. plot represents the differential cross sections while the r.h.s. plot shows the same distributions normalized to the corresponding total cross sections.
The theory uncertainty bands represent renormalization and factorization scale sensitivity as explained in the text. The data are taken from the CMS measurement~\cite{CMS:2025zbe, CMS:hepdata157848}.}
\label{fig:cms_1}
\end{figure*}
For the transverse momentum of the hard photon in the top row of
Fig.~\ref{fig:cms_1}, we observe that the first three bins agree within $5\%$
with both theoretical predictions. However, the high-energy tail of the
distribution is slightly better described by the on-shell calculation.
In the bottom row of Fig.~\ref{fig:cms_1}, the transverse momentum of the
hardest lepton is presented. The entire distribution is again well described by
both predictions.  Only in the $80-100$ GeV bin are both predictions too high.
As both neighboring bins agree within $3\%$ with the theoretical predictions,
this suggests that this might be a fluctuation. Moreover, the full off-shell
prediction even describes the tail of the distribution within $3\%$, while the
on-shell calculation starts to deviate by $16\%$.

\begin{figure*}[htbp]
\includegraphics[width=0.48\textwidth]{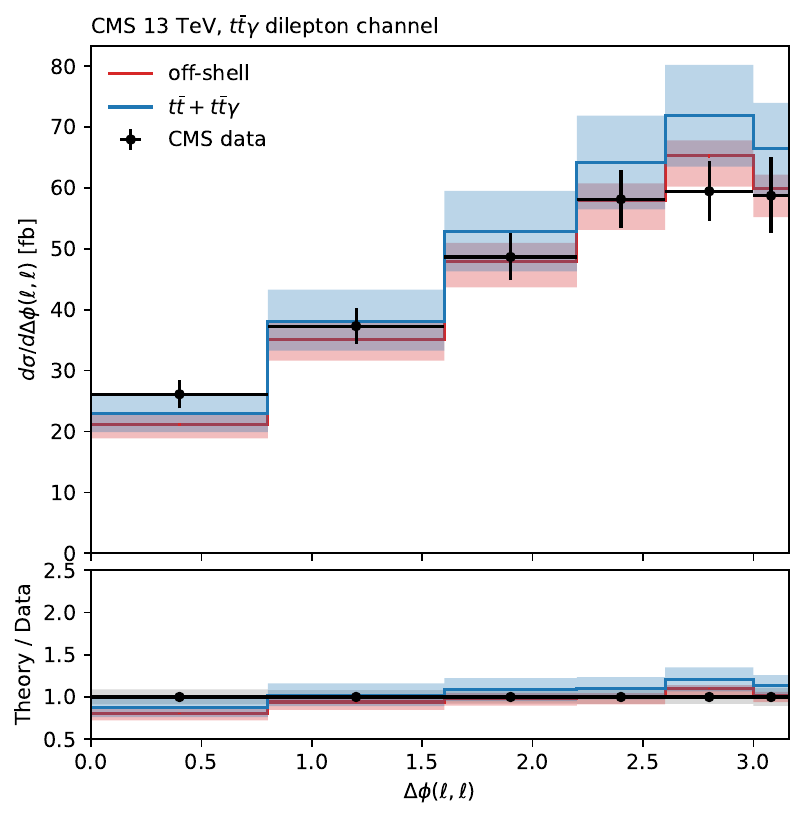}
\includegraphics[width=0.48\textwidth]{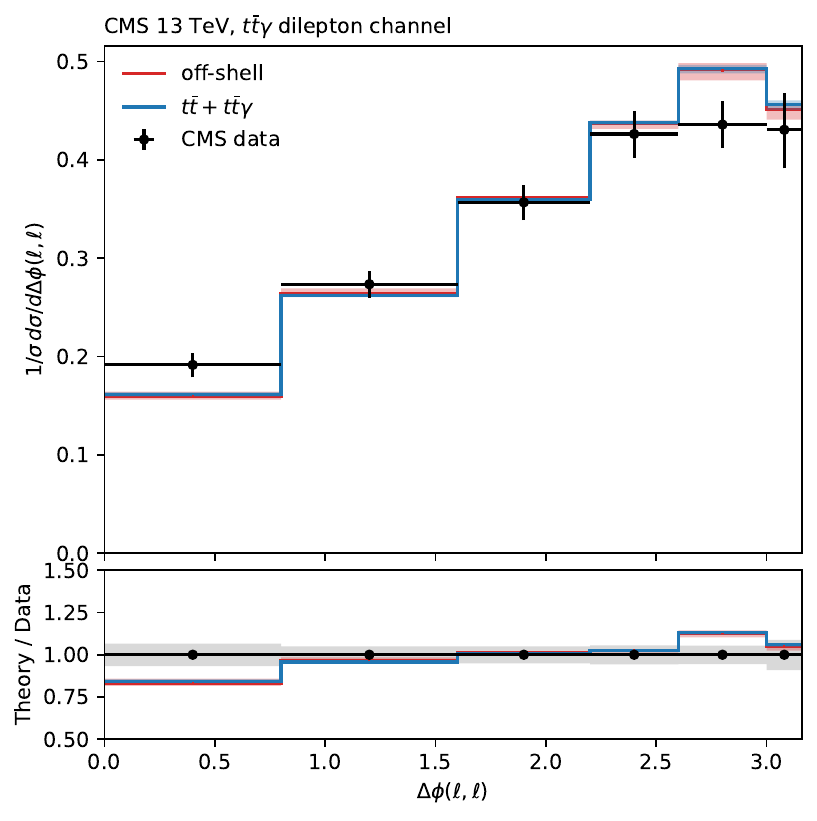}
\caption{Differential cross section distributions for the azimuthal angle
$\Delta \Phi$ between charged leptons. For each observable, the l.h.s. plot represents the differential cross sections while the r.h.s. plot shows the same distributions normalized to the corresponding total cross sections. The theory uncertainty bands represent renormalization and factorization scale sensitivity as explained in the text. The data are taken from the CMS measurement~\cite{CMS:2025zbe, CMS:hepdata157848}.}
\label{fig:cms_2}
\end{figure*}
At last, we present the azimuthal angle difference between the leptons in
Fig.~\ref{fig:cms_2}. As before, both theoretical predictions agree with each
other and show a slight shape difference with respect to the measurement.
While the same conclusion can be drawn as in the case of ATLAS, the shape
differences for CMS are larger than before.

\section{Conclusions}
\label{sec:conclusions}
In this paper we have presented for the first time theoretical predictions for
off-shell $\ttA$ production at the LHC in the dilepton channel
($pp\to\ell^+\nu_\ell\ell^{\prime -}\bar\nu_{\ell^\prime}b\bar{b}\gamma$)
interfaced with parton shower at NLO QCD within the resonance-aware
\powhegres{} framework. These predictions can be compared with experimental
data at particle level and are therefore potentially less prone to ambiguities
that may be introduced in the data unfolding procedure. This advancement is particularly
relevant in searching for hints of new physics in $\ttA$ data where new physics
can affect the $\ttA$ final state in both production and decay as well as
through all possible channels that generate the final-state signature of
interest (e.g. $pp\to\ell^+\nu_\ell\ell^{\prime
-}\bar\nu_{\ell^\prime}b\bar{b}\gamma$). Interestingly, recent experimental
studies have looked at the possibility of searching for new-physics effective
interactions by combining measurements of $\ttA$ and other top-quark associated
production processes (e.g. $t\bar{t}+X$ with $X=W,Z$) in leptonic final
states~\cite{CMS:2023xyc,ATLAS:2026nlq}. In this context, our results allow one
to generate full-fledged NLO QCD off-shell $pp\to\ell^+\nu_\ell\ell^{\prime
-}\bar\nu_{\ell^\prime}b\bar{b}\gamma$ SM events, and could be generalized to include effective field theory interactions at the level of the
full final-state signature in the future.

We have compared $\ttA$ off-shell to on-shell predictions obtained by combining
NLO QCD $\ttA$ and NLO QCD $t\bar t$ on-shell production with photon emission
from the QED shower, both matched to LO spin-correlated decays in the NWA.
While the two approaches agree within a few percent on fiducial total cross
sections and show very minor differences on observables involving leptons and
$b$-jets alone, they reveal substantial shape differences in differential
distributions built from hard photon emission off the decay products or hard
QCD radiation. 

In the comparison with ATLAS and CMS data, off-shell predictions provide a more
consistent description of most differential distributions in the critical
regions where off-shell and on-shell results differ the most, although we notice an
overall 20\% normalization difference with respect to ATLAS data whereas the
comparison with CMS differential data show good agreement in both shape and
normalization.

The results presented in this paper represent an important step towards a
comprehensive off-shell analysis of $t\bar{t}+X$ dilepton and single-lepton
signatures, calculated at NLO in the SM and interfaced with parton shower event
generators. They are a crucial tool to constrain new physics effective
interactions that may influence multiple top-quark associated production modes.
In this context, $\ttA$ production plays an important role since its
final-state signatures contain a stable gauge boson and therefore consist of
less-resonant and lower-multiplicity final states. Moving forward, the same
approach could be extended to other $t\bar{t}+X$ processes and used to improve
current constraints on new-physics effective interactions via top-quark
measurements.

\begin{acknowledgments}
The work of F.F.C., A.H., and L.R. has been supported in part by the U.S.
Department of Energy under grant DE-SC0010102.
M.K. acknowledges financial support through the DGAPA-PAPIIT grant IA103126 at
UNAM, and the SECIHTI ``Ciencia B\'{a}sica y de Frontera'' grant
CBF-2025-I-615. 
M.K. acknowledges the Instituto de F\'{i}sica (UNAM) for providing computing
infrastructure and Carlos Ernesto L\'{o}pez Natar\'{e}n for his HPC support.
This work was performed in part at the Aspen Center for Physics, which is
supported by the National Science Foundation grant PHY-2210452 and by a grant
from the Simons Foundation (1161654, Troyer).
AI tools assisted in the creation of the plots and proofreading the article.
\end{acknowledgments}

\bibliography{main}
\end{document}